\documentclass[aps,prl,reprint,amsmath,amssymb]{revtex4-2}
\usepackage[T1]{fontenc}
\usepackage{lmodern}
\input{glyphtounicode}
\usepackage{graphicx,booktabs,xurl}
\usepackage[hidelinks]{hyperref}
\begin{document}
\title{Long-time shear stress and density fluctuations in free-draining Brownian hard spheres}
\author{Zijian Liu}
\thanks{These authors contributed equally.}
\author{Julian Olszewski}
\thanks{These authors contributed equally.}
\author{Jie Xu}
\email[Contact author: ]{jiexu@uic.edu}
\affiliation{Department of Mechanical and Industrial Engineering, University of Illinois Chicago, Chicago, Illinois, USA}
\begin{abstract}
How much shear stress survives after neighboring particles diffuse apart? For free-draining Brownian hard spheres, a theory based on equilibrium structure and diffusion predicts the correct decay law but only 9/25 of the tail amplitude in the dilute limit. We show that two diffusing density modes carry the entire leading tail through third order in density. We trace the missing contribution to how the stress accumulated during brief particle encounters changes with density. At finite concentrations, simulations at fixed delay favor this density derivative over pair counting.
\end{abstract}
\maketitle

After a small shear strain, neighbors can diffuse apart long before a local density fluctuation decays. How much shear stress survives in that fluctuation?

\begin{figure*}[t]
\centering
\includegraphics[width=.97\textwidth]{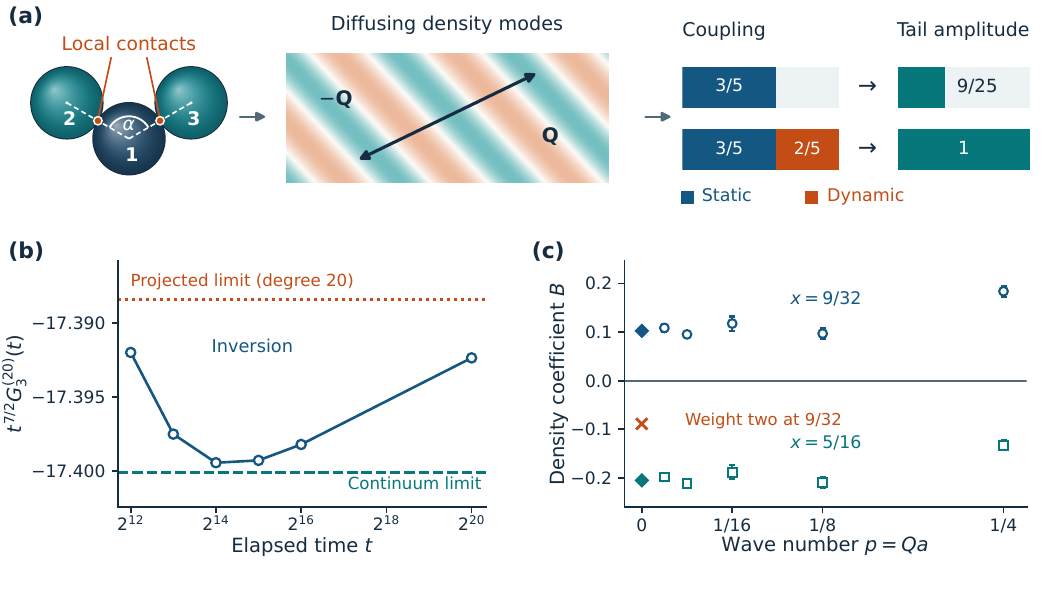}
\caption{From brief encounters to the stress tail. (a) Dilute coupling and amplitude relative to their full values. (b) The degree-20 inversion passes near the continuum result (green) on its way to the projected limit (orange). (c) First density correction at two diffusive delays. Open symbols show three-sphere estimates with one sampling standard error. Diamonds give long-wave limits. Between the predicted zeros, the sign distinguishes weight three (blue diamond) from weight two (cross). AI-assisted plotting code drew the schematic and plotted the data.}\label{fig:time}
\end{figure*}

Consider equilibrium Brownian hard spheres with constant mobility and no hydrodynamic interactions. At long times $u$ the pair stress response decays as $u^{-7/2}$~\cite{r1}. Coupling the stress to two diffusing density modes through the equilibrium structure gives the same power~\cite{hk,banchio}, yet recovers only 9/25 of the amplitude [Fig.~\ref{fig:time}(a)]. Mode coupling also underestimates the dilute velocity autocorrelation tail of a tagged sphere~\cite{mandal}. Does another slow mode carry the missing stress, or do the same two modes carry more stress than the static calculation predicts?

We show that the two modes carry the entire leading tail through third order in density. Denser regions have more encounters, and a third particle can change the stress accumulated during an encounter. The density derivative of the integrated stress response measures both effects. It counts all three particles in a triple, even when only two are in contact.

An integral of force correlations enters the density response to a moving tracer~\cite{fk}. Derivatives of diffusivity enter fluctuating diffusion~\cite{vb}, and derivatives of viscosity enter dissipative couplings in a Newtonian hard-sphere fluid~\cite{vz}. Shear also couples to density fluctuations in near-critical colloids~\cite{let}. Here the third particle lets us test the coupling independently of the tail.

\emph{What sets the amplitude?}---Let $\mathcal G(u)$ be the Brownian shear stress per unit step strain at time $u$. For spheres of radius $a$ and number density $n$, the volume fraction is $\phi=4\pi a^3n/3$. The solvent viscosity $\eta_s$ sets the free diffusivity $D_0=k_{\rm B}T_{\rm bath}/(6\pi\eta_s a)$. We expand the response at fixed time, subtracting isolated pairs before integrating over the third center~\cite{r3}. Denoting coefficient extraction by $[n^j]$, we define
\begin{equation*}
 \eta_\star(n)=\sum_{j=2}^3 n^j\int_0^\infty [n^j]{\cal G}(u)\,du .
\end{equation*}
The steady Brownian viscosity $\eta_B$ integrates the full response at fixed density. Identifying its expansion with the expression above would require control of higher orders over all times.

Two waves can couple to uniform stress only if their wave vectors sum to zero. Shear symmetry supplies a factor $Q_xQ_y$ at each end of the stress correlation. These four powers of wave number and three from the integration measure explain the decay law, since diffusion selects $Q\sim u^{-1/2}$. The coupling at each end sets the amplitude.

Write $S_0$ for the long-wave limit of the static structure factor and $\widehat c(Q)=\widehat c(0)+C_2 Q^2+\cdots$ for the direct correlation transform. Through first order in density the coupling is
\begin{equation}
 \Gamma_\sigma=k_{\rm B}T_{\rm bath} C_2+
       \frac{2D_0}{n S_0}\frac{d\eta_\star}{dn}.
 \label{eq:vertex}
\end{equation}
We vary density at fixed $a,D_0$ and temperature. With collective diffusivity $D_c=D_0/S_0$ (see, e.g., Ref.~\cite{gvb}), we find for $j=2,3$
\begin{equation}
 \lim_{u\to\infty}u^{7/2}[n^j]{\cal G}(u)
 =[n^j]\frac{n^2 S_0^2\Gamma_\sigma^2}
 {16\pi^{3/2} k_{\rm B}T_{\rm bath}(2D_c)^{7/2}} .
 \label{eq:hydro}
\end{equation}

\emph{Why a viscosity derivative?}---For $N$ spheres define $\rho_{\mathbf Q}=\sum_{j=1}^N\exp(-i\mathbf Q\cdot\mathbf x_j)$. Correlate the volume integral of shear stress at time $u$ with $|\rho_{\mathbf Q}|^2-N$ at time zero. Denote the result per unit volume by $C(\mathbf Q,u)$. Affine shear fixes the initial correlation~\cite{fc} and hence the first term in Eq.~\eqref{eq:vertex}. At fixed direction and fixed $Q^2u>0$ as $Q\to0$, we obtain through third order
\begin{equation}
 C(\mathbf Q,u)=2n^2 S_0^2\Gamma_\sigma Q_xQ_y
 e^{-2D_cQ^2u}+o(Q^2).
 \label{eq:mixed}
\end{equation}
The density expansion includes the exponential.

A local argument explains the derivative. A density gradient drives particles through the solvent with velocity $\mathbf v=-(D_c/n)\nabla\delta n$. Consider a local viscous stress~\cite{heras} of the form $\eta_B(n+\delta n)(\partial_x v_y+\partial_y v_x)$. With constant viscosity, opposite shears cancel over a period. A density-dependent viscosity breaks the cancellation. Integrating by parts gives, to quadratic order,
\begin{equation}
 \frac{2D_c}{n}\eta_B'(n)
 \int (\partial_x\delta n)(\partial_y\delta n)\,dV .
 \label{eq:local}
\end{equation}
The argument requires stress and its density derivative to relax well before the wave. At the first two density orders we can dispense with this assumption.

Applying the density evolution equation~\cite{vf} to the two modes separates collective diffusion from the contact terms $R_z$. In units of $a,D_0,k_{\rm B}T_{\rm bath}$, with tildes denoting Laplace transforms at rate $z$,
\begin{align}
 (z+2Q^2/S(Q))\widetilde C &= C(\mathbf Q,0)+2Q^2 R_z^\perp,\nonumber\\
 R_z^\perp &= R_z+(1/S(Q)-1)\widetilde C .
 \label{eq:remove}
\end{align}
A distant third sphere contributes $n^3\widehat m\,\widehat p_z$ to the contact terms. Here $m$ is minus the indicator of the exclusion sphere. The pair coefficient $\widehat p_z$ of the transformed correlation contains $Q_xQ_y/(z+2Q^2)$, which depends on how the rate and wave number approach zero. Since $1/S-1=-n\widehat m+O(n^2)$, the second line cancels the entire distant contribution before either limit.

The remaining contact integral has a joint limit (Sec.~S3~\cite{sm}). One mode supplies a longitudinal stress. The other weights it by a density fluctuation. Each particle in the encounter can supply that fluctuation, but a contacting pair excludes the third center from the union of two balls. Accounting for this missing volume converts the pair and triple weights into the operator $nS_0\partial_n$ acting on the stress correlation. The $xy$ and $yx$ components in the longitudinal projection contribute equally, giving $R_z^\perp\to 2(Q_xQ_y/Q^2)nS_0\eta_\star'(n)$. Inserting this limit into Eq.~\eqref{eq:remove} gives the dynamic term in Eq.~\eqref{eq:vertex}.

\emph{Can any other mode contribute?}---The mixed correlation could miss stress orthogonal to density waves. Let $B_s$ be the stress evolved to half time $s=u/2$. By reversibility $\mathcal G(2s)=[B_s,B_s]$, where brackets denote correlations per volume in thermal units.

Construct $H_s$ by summing over pairs with Fourier kernel $2\Gamma_{\sigma,0}Q_xQ_y\exp(-2sQ^2)$, where $\Gamma_{\sigma,0}$ is the dilute coupling. The pair error and the connected triple field have $L^2$ norms $O(s^{-11/4})$ and $O(s^{-2})$. Even after integration over the third center their cross term is $O(s^{-31/8})$ (Sec.~S3). Thus $[B_s-H_s,B_s-H_s]=o(s^{-7/2})$ at both orders, giving
\begin{equation}
 {\cal G}(2s)=2[B_s,H_s]-[H_s,H_s]+o(s^{-7/2}).
 \label{eq:half}
\end{equation}
The first term samples the mixed correlation in Eq.~\eqref{eq:mixed}. In the second, correlations between distinct pairs restore the equilibrium factor $S_0^2$. A squared first-order change of the pair kernel would enter only at fourth order in density. Thus the two density modes exhaust the leading tail through third order, and Gaussian integration gives Eq.~\eqref{eq:hydro}.

\emph{Tail amplitude.}---In physical units $\eta_\star/\eta_s=(12/5)\phi^2+\Theta\phi^3$ with $\Theta\simeq1.8267$~\cite{r1,r4}. Taking the screened response to zero rate identifies the third coefficient with the steady energy bounded in Ref.~\cite{r4} (End Matter). In Eq.~\eqref{eq:vertex} the viscosity derivative supplies two fifths of the dilute coupling. The static term supplies three fifths. Squaring the coupling explains why the static prediction~\cite{banchio} recovers only $9/25$ of the amplitude (Sec.~S3).

Measure time in diffusion units $\tau=a^2/D_0$ and write $t=u/\tau$ and $G_j(t)=[\phi^j]\tau{\cal G}(u)/\eta_s$. Expanding both the coupling and $S_0=1-8\phi+\cdots$ in Eq.~\eqref{eq:hydro} gives
\begin{align}
 G_2(t)&\sim \frac{4}{3\sqrt{2\pi}}\,t^{-7/2},\nonumber\\
 R_\infty&=\lim_{t\to\infty}\frac{G_3(t)}{G_2(t)}
 =-\frac{269}{8}+\frac{\Theta}{2}\simeq-32.71 .
 \label{eq:tail}
\end{align}
Increasing density strengthens the coupling. It also suppresses large-scale number fluctuations and speeds their decay. These last two effects dominate through the factor $S_0^2D_c^{-7/2}\propto S_0^{11/2}$. The first correction is therefore negative. The truncated amplitude vanishes near $\phi=0.03$, but this zero sets no physical threshold.

\emph{A check at contact.}---The low-rate expansion of the three-sphere response recovers Eq.~\eqref{eq:tail} (End Matter). Numerical inversion at fixed spatial resolution, checked by a Talbot rule~\cite{talbot}, passes close to the continuum value before approaching a different limit [Fig.~\ref{fig:time}(b), Sec.~S4].

The difficulty lies in how contacts enter the stress. On each contact face, the other two pair fields leave an excess normal derivative $e_z$. Let $\chi_z$ correct this error and let $\mathcal Y=n_xn_y$ describe the orientation of the unit contact normal $\mathbf n$. Summing over the contact faces $\Sigma$, reciprocity gives
\begin{equation}
 D(z)=-2P\int_\Sigma\mathcal Y\chi_z
     =P(W_z+E_z).
 \label{eq:trace}
\end{equation}
Here $P=27/(64\pi^2)$, and $W_z$ and $E_z$ are the work of the excess derivative on the pair fields and on the correction, respectively. At zero rate $W_0=0$ and $D(0)=\Theta$. A small error in the energy can still leave a large error in the surface integral, which extends to arbitrarily distant third particles.

We measured this integral directly by event-driven Brownian dynamics~\cite{r7}. By reversibility we can start at a contact weighted by the known excess derivative and sum the orientation factor at later collisions with their local-time weights. At zero rate, integrating to time 128 gives $D_{128}(0)=1.829\pm0.017$, close to the steady value and below the unconstrained projected trace of 1.958. The uncertainty covers sampling alone (Sec.~S9).

\emph{Counting the third particle.}---Acting on $n^j$, the derivative $n\partial_n$ gives a weight $j$. Pair counting instead replaces $\eta_\star'$ by $2\eta_\star/n$. This preserves the pair response and assigns weight two to a triple.

Set $p=Qa$ and measure the delay on the diffusion time of the two modes, $x=2D_0Q^2u=2p^2t$. For $Q_xQ_y\ne0$ expand at fixed wave number and time,
\begin{equation}
 \frac{C(\mathbf Q,u)}{C(\mathbf Q,0)}
 =X(p,t)+\phi B(p,t)+O(\phi^2).
 \label{eq:normalized}
\end{equation}
As $p\to0$ at fixed $x>0$, Eq.~\eqref{eq:mixed} gives $X\to(5/3)e^{-x}$ and
\begin{equation}
 \lim_{p\to0}e^x B\left(p,\frac{x}{2p^2}\right)
 =\frac{25}{8}+\frac5{12}\Theta-\frac{40}{3}x .
 \label{eq:joint}
\end{equation}
The stronger coupling raises the amplitude after local relaxation. Faster collective diffusion then reverses the sign of $B$ at $x=0.29146$. Pair counting lowers the intercept by $5\Theta/36$ without changing the slope and moves the zero to 0.27243. Between the zeros, at $x=9/32$, the derivative predicts a positive correction and pair counting a negative one [Fig.~\ref{fig:time}(c)].

At finite wavelength we combined a sampled collision integral with analytic contributions from the isolated pair, excluded volume and distant third particle (Secs.~S6 and S8). All five waves give positive estimates at the chosen delay and negative ones at $x=5/16$. The signs alone cannot determine the weight. For the two longest waves, Eq.~\eqref{eq:joint} converts the interpolated zeros to effective weights of $2.96\pm0.03$ and $3.03\pm0.04$ (Table~S1).

At fixed delay the derivative acts on stress accumulated up to that time. Pooling the three-sphere estimates at $t=0.29$ gives a weight of $3.00\pm0.02$ (Sec.~S5). The errors on all three weights describe sampling alone. Both tests use the same collision rule and can share a step bias.

\begin{figure*}[t]
\centering
\includegraphics[width=\textwidth]{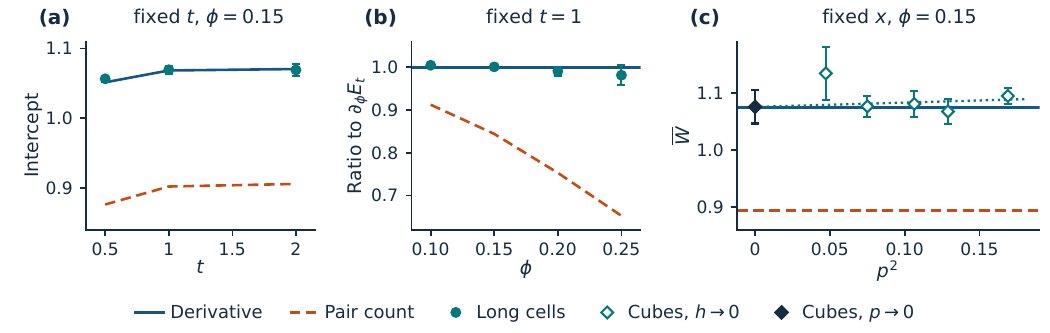}
\caption{Does the stress increment follow the density derivative? (a) Long-wave intercepts at fixed delays in elongated cells at $\phi=0.15$. (b) Intercepts at $t=1$ divided by $\partial_\phi E_t$. (c) Open diamonds give the mean increment $\overline W$ at fixed diffusive delays and $\phi=0.15$ after the finite-wave pair correction and linear extrapolation in step size. The dotted fit in $p^2$ gives the filled diamond. Solid and dashed lines give the derivative and pair count from separate stress simulations. Bars give one sampling standard error at fixed corrections and, for open diamonds, fixed $S_0$. Panel (b) neglects a small covariance. AI-assisted plotting code displayed the data.}\label{fig:bd}
\end{figure*}

\emph{Separating amplitude from decay.}---Can we divide out the decay of the waves? The first density correction to the logarithm of the normalized response is $R_p(x)=B/X$ at $t=x/(2p^2)$. Its leading wavelength correction contains a constant from the steady three-sphere field. Taking a difference between two fixed positive delays removes that constant (Sec.~S7),
\begin{equation}
 \frac{R_p(x_2)-R_p(x_1)}{x_2-x_1}
 =-8+\frac{296}{45}p^2+o(p^2).
 \label{eq:dispersion}
\end{equation}
A single reflected pair gives the same slope through order $p^2$ for the first density correction to $\log f^2$, where $f(p,t)$ is the normalized density autocorrelation~\cite{scattering}. Equilibrium structure and both bulk and shear viscosity contribute to this wavelength correction~\cite{vf,bulk}. We can therefore isolate the amplitude by dividing out the measured decay,
\begin{equation}
 \mathcal A_p(x,\phi)=
 \frac{C(\mathbf Q,u)}{C(\mathbf Q,0) f(p,t)^2}.
 \label{eq:amp}
\end{equation}
Through first order in concentration, its long-wave limit is $\Gamma_\sigma/(k_{\rm B}T_{\rm bath} C_2)$ and even the correction of order $p^2$ is independent of delay.

\emph{Measuring the stress increment.}---To isolate the dynamic contribution, we subtract the initial correlation from $C/f^2$. Subtraction also cancels much of the sampling noise. Let $\mathcal C_\parallel(t)$ correlate the volume integral of traceless stress along the wave with $|\rho_{\mathbf Q}(0)|^2$ in thermal units. With $E_\star=\eta_\star/\eta_s$, we obtain
\begin{equation}
 \begin{aligned}
 Z_p(x)&=\frac{27}{16Np^2S_0}
 \left[\frac{\mathcal C_\parallel(t)}{f(p,t)^2}
 -\mathcal C_\parallel(0)\right],\\
 \lim_{p\to0}[\phi^j]Z_p(x)&=[\phi^j]E_\star'(\phi),\qquad j=1,2 .
 \end{aligned}
 \label{eq:increment}
\end{equation}
This bulk result holds at fixed $x>0$ (Sec.~S10). At second order in concentration the first delay dependence enters at order $p^3$. Direct subtraction requires the long-wave structure factor but avoids fitting its curvature.

\emph{Fixed delay.}---Over a fixed time interval a sufficiently long wave barely decays. It acts locally as a change in particle number. Number conservation lets us replace the correlation with that fluctuation by a density derivative. Writing $E_t(\phi)=\eta_s^{-1}\int_0^{\tau t}{\cal G}(u)\,du$, we obtain
\begin{equation}
 \lim_{p\to0}Z_p=\partial_\phi E_t(\phi)\qquad(t\ \text{fixed}).
 \label{eq:fixeddelay}
\end{equation}
At finite concentration this step requires the locality, integrability and equilibrium assumptions in Sec.~S11. Through second order in concentration it follows directly from the particle calculation (Secs.~S5 and S10).

In elongated cells we extrapolated the increment to zero wave number at fixed delays [Fig.~\ref{fig:bd}(a)]. At $t=1$, all four intercepts from 10\% to 25\% volume fraction lie within two standard errors of the derivative measured on separate trajectories [Fig.~\ref{fig:bd}(b)]. With shared calibration errors included, they exceed the pair prediction $2E_t/\phi$ by more than 13 standard errors. The separation persists without the calibration corrections, although restricting the fit to waves that have decayed least reduces the precision (Sec.~S10).

\emph{Fixed diffusive time.}---The stress tail probes a different limit. At fixed $x$ the observation time grows as the square of the wavelength. If the stress response and its density derivative relax much faster than the wave, the increment should plateau at the derivative of $E=\eta_B/\eta_s$.

At 15\% volume fraction we simulated five cubes of 128 to 864 spheres. In each cube we subtracted the exact finite-wave pair shift and averaged over three diffusive delays to obtain $\overline W$. At each wavelength a linear fit to the three coarser steps predicted the independent result at the finest step within two standard errors (Table~S3). Extrapolating all four steps linearly in step size and then in squared wave number gives $1.076\pm0.029$ [Fig.~\ref{fig:bd}(c)]. Separate stress simulations give $1.074\pm0.015$ for the derivative and $0.894\pm0.006$ for pair counting. Both benchmarks average $E_t$ over $1\le t\le 2$. The sampling errors do not bound the effect of later relaxation.

How robust is this distinction? Both predictions fit the data if the step correction includes linear and square-root terms that vary with wavelength. In these cubes a cubic wave-number term scales as the inverse particle number. A plateau requires the same intercept at all delays. The primary fit gives a rise of $0.090\pm0.043$ from the first delay to the last. Other fits give similar rises with larger uncertainties (Table~S4). Under the primary fit, a joint test of equal intercepts gives $\chi^2=5.12$ for two degrees of freedom (Sec.~S10).

At this concentration the known three-particle contribution $\Theta\phi^2$ accounts for about a quarter of the gap between the two benchmarks. Most of the difference tests the extension to higher orders. At the available wavelengths, density and stress can relax on comparable time scales. The finite-concentration plateau remains unresolved.

\emph{Encounters and density waves.}---Diffusion sets the lifetime of a density wave. The stress it carries depends on how a change in density alters brief encounters. Together with the static coupling, the derivative of the integrated stress response accounts for the entire leading tail through third order. At finite concentration, fixed-delay data favor this derivative over pair counting.

\begin{acknowledgments}
\interlinepenalty=10000
Julian Olszewski acknowledges support from the University of Illinois Chicago Chancellor's Undergraduate Research Award (CURA). This work used the Delta system at the National Center for Supercomputing Applications [award OAC 2005572] through allocation MCH260093 from the Advanced Cyberinfrastructure Coordination Ecosystem: Services \& Support (ACCESS) program~\cite{access}, which is supported by the U.S. National Science Foundation grants \#2138259, \#2138286, \#2138307, \#2137603, and \#2138296.
\end{acknowledgments}

\noindent\textit{Conflicts of Interest.}---The authors declare no conflicts of interest.

{\interlinepenalty=10000
\noindent\textit{AI Use Disclosure.}---The authors directed the study and are responsible for its content. Claude Opus 5.5--5.6 (Anthropic) and Codex with GPT-6--6.3 (OpenAI) assisted with derivations, literature review, code, simulations, analysis, figures and writing. Claude Fable 5.2 (Anthropic) helped develop the physical interpretation. Both Fable and Gemini 4 Neon (Google) assisted with critical review. Checks included exact arithmetic, independent derivations and Brownian simulations.\par}

\noindent\textit{Data Availability.}---The authors will release the data and code through INDIGO, the institutional repository of the University of Illinois Chicago~\cite{data}.

\appendix
\section*{End Matter}
\emph{Contact work and the three-body stress.}---In units of $a$ and $\tau$, write $c_j(z)$ for the Laplace transform of $G_j$. For $N$ spheres the transformed field obeys the diffusion equation with an inward flux at each contact,
\begin{align}
 (z-\textstyle\sum_i\nabla_i^2)\psi_N&=0,\quad r_{ij}>2,\nonumber\\
 N_{ij}\psi_N&=2\mathcal Y(\mathbf n_{ij}),\quad r_{ij}=2.
 \label{eq:flux}
\end{align}
Here $\mathbf n_{ij}$ points from sphere $i$ to $j$, $N_{ij}=\mathbf n_{ij}\cdot(\nabla_j-\nabla_i)$ and $\mathcal Y(\mathbf n)=n_x n_y$. The pair field is $\psi_{ij}=F(r_{ij})\mathcal Y(\mathbf n_{ij})$. With $k=\sqrt{z/2}$ and $\Re k>0$, it gives~\cite{r1}
\begin{equation}
 \begin{aligned}
 F(r)&=-\frac{16e^{-k(r-2)}(3+3kr+k^2r^2)}
 {r^3(9+18k+16k^2+8k^3)},\\
 c_2&=-\tfrac{18}{5}F(2).
 \end{aligned}
 \label{eq:pair}
\end{equation}

For three spheres the pair sum $\psi^K=\sum_{i<j}\psi_{ij}$ solves the bulk equation. On each contact face the other two pairs supply an excess flux $e_z=N_{ij}(\psi^K-\psi_{ij})$. Thus the remaining field $\chi_z=\psi_3-\psi^K$ has flux $-e_z$. Integrating over all faces with contact area and third-center volume measure defines $L_z(f)=\int_\Sigma e_z f$. Reciprocity gives the connected response
\begin{align}
 c_3(z)&=P(W_z-C_z+E_z),\quad P=\frac{27}{64\pi^2},\nonumber\\
 W_z&=L_z(\psi^K),\qquad E_z=L_z(\chi_z).
 \label{eq:decomp}
\end{align}
The geometric term $-PC_z$ includes $5c_2/2$ from the overlap of the exclusion volumes and an integral over the directions blocked to the third center. For real $z>0$, $E_z$ is a sum of squared gradients and a positive mass term. All spectator integrals are taken at positive screening before the steady limit.

At zero rate $W_0=C_0=0$ and $\Theta=P E_0$ by the trace limit and explicit work in Sec.~S2.

\emph{Connected contact stress.}---Use relative coordinates $\mathbf r=\mathbf x_2-\mathbf x_1$ and $\mathbf q=\mathbf x_3-\mathbf x_1$ in the allowed domain $\Omega$. On face $ij$, let $\mathcal A_{ij}$ be the positions available to the third center $\mathbf x_\ell$. The coefficient linear in number density of the contact response is
\begin{equation}
 g^{(1)}_{ij}=\tfrac{10\pi}{3}\psi_{ij}+
 \int_{\mathcal A_{ij}}(\psi_3-\psi_{ij})\,d^3 x_\ell .
\end{equation}
Its shear moment is $c_3=-8P\sum_{i<j}\int_{S^2}\mathcal Y g^{(1)}_{ij}\,d\mathbf n$. The overlap and blocked caps give
\begin{equation}
 -PC_z=\tfrac52 c_2+\tfrac{27}{80}
 \int_2^4(4-r^2/4)r^3 F(r)\,dr .
\end{equation}
For the remaining term, integrate the diffusion equation by parts. With $dV=d^3r\,d^3q$,
\begin{align}
 \mathcal D_z(v,f)&=\int_\Omega\left(\sum_i\nabla_i v\cdot\nabla_i f+zvf\right)dV,\nonumber\\
 \mathcal D_z(\chi_z,f)&=L_z(f).
\end{align}
Putting $f=\chi_z$ gives positivity at positive real $z$. Putting $f=\psi^K$ with a large-distance cutoff and transferring the derivatives to the pair sum gives $W_z=-\int_\Sigma 2\mathcal Y\chi_z-E_z$. A weight exponential in the sum of the two smallest gaps controls removal of the cutoff and inversion at positive time~\cite{sm}.

\emph{Steady normalization.}---Let $L_e$ be the load on one face. On symmetric tests the three faces give $L_0=3L_e$. Equations (15), (18), and (20) of Ref.~\cite{r4} then yield
\begin{equation}
 \Theta=P\mathcal D_0(\chi_0,\chi_0)
 =\frac{81}{32\pi^2}\frac{L_e(\chi_0)}2 .
\end{equation}
For a steady trial field $v$ define
\begin{equation*}
 \mathcal F(v)=P[2L_0(v)-\mathcal D_0(v,v)] .
\end{equation*}
Its gap from $\Theta$ is $P$ times the squared dual norm of the residual. The rational trials of Ref.~\cite{r4} give $1.8266948<\Theta<1.8267157$.

\emph{Tail and inversion.}---Writing $d_2,d_4$ for analytic terms, we obtain
\begin{equation}
 c_3=\Theta+d_2 k^2+d_4 k^4+
 \frac{4304-64\Theta}{45}k^5+O(|k|^6).
\end{equation}
The inner and outer parts of $PW_z$ contribute $2696/225$ and $13952/225$ to the coefficient of $k^5$. The cap and overlap add $1624/75$ and the energy contributes $-64\Theta/45$~\cite{sm}. Since $\Gamma(-5/2)<0$, the $k^5$ term gives the negative $t^{-7/2}$ tail of $G_3$. In the spatial projection, whitening the sum of the stiffness and mass matrices and diagonalizing the transformed mass gives the energy $\sum_i b_i(z)^2/[1+(z-1)\lambda_i]$ for loads $b_i$ and mass eigenvalues $\lambda_i$. The square preserves analytic continuation.
\end{document}


\setlength{\abovedisplayskip}{9pt plus 2pt minus 3pt}
\setlength{\belowdisplayskip}{9pt plus 2pt minus 3pt}
{\centering
{\large\bfseries Supplemental Material for\par}
{\Large\bfseries Long-time shear stress and density fluctuations in free-draining Brownian hard spheres\par}
\medskip
Zijian Liu, Julian Olszewski, and Jie Xu\par
{\small Department of Mechanical and Industrial Engineering,\\
University of Illinois Chicago, Chicago, Illinois, USA\par}}
\medskip

\noindent\textbf{Guide to the calculations.} The first column refers to the Letter.
\par\smallskip
\begin{tabular*}{\linewidth}{@{}l@{\extracolsep{\fill}}llr@{}}
\toprule
Result & Calculation & Section & Page\\
\midrule
Eq.~(8), End Matter & \hyperref[sec:s1]{Contact identity and its inversion} & \hyperref[sec:s1]{S1} & \pageref{sec:s1}\\
Eq.~(7), End Matter & \hyperref[sec:s2]{Long-time expansion of the stress} & \hyperref[sec:s2]{S2} & \pageref{sec:s2}\\
Eqs.~(1)--(7) & \hyperref[sec:s3]{Viscosity derivative and density coupling} & \hyperref[sec:s3]{S3} & \pageref{sec:s3}\\
Fig.~1(b) & \hyperref[sec:s4]{Projection and contact error} & \hyperref[sec:s4]{S4} & \pageref{sec:s4}\\
$t=0.29$ test & \hyperref[sec:s5]{Stress accumulated at fixed time} & \hyperref[sec:s5]{S5} & \pageref{sec:s5}\\
Eqs.~(9), (10) & \hyperref[sec:s6]{Mixed response at finite wave number} & \hyperref[sec:s6]{S6} & \pageref{sec:s6}\\
Eqs.~(11), (12) & \hyperref[sec:s7]{Quadratic and cubic wave corrections} & \hyperref[sec:s7]{S7} & \pageref{sec:s7}\\
Fig.~1(c) & \hyperref[sec:s8]{Sign test from collision trajectories} & \hyperref[sec:s8]{S8} & \pageref{sec:s8}\\
Eq.~(8) & \hyperref[sec:s9]{Independent contact measurement} & \hyperref[sec:s9]{S9} & \pageref{sec:s9}\\
Eq.~(13), Fig.~2 & \hyperref[sec:s10]{Stress increments in periodic cells} & \hyperref[sec:s10]{S10} & \pageref{sec:s10}\\
Eq.~(14) & \hyperref[sec:s11]{Increment at fixed delay} & \hyperref[sec:s11]{S11} & \pageref{sec:s11}\\
\bottomrule
\end{tabular*}

\section{S1. Contact identity and inversion}\label{sec:s1}
Set $a=D_0=1$ and let $c_j(z)$ be the Laplace transform of $G_j(t)$, with $I_j(t)=\int_0^tG_j(v)\dd v$.
We use $k=\sqrt{z/2}$ with $\Re k>0$, the pair field $F$ and the contact functional $L_z$ of the End Matter. On face 12 the excess flux is $e_z=\bn\cdot[\nabla\psi(\bq)-\nabla\psi(\bq-2\bn)]$ with $\psi(\br)=F(r)\mathcal Y(\br/r)$. Let $\br=\mathbf x_2-\mathbf x_1$, $\bq=\mathbf x_3-\mathbf x_1$ and $\Omega=\{|\br|,|\bq|,|\bq-\br|>2\}$. Here $r=|\br|$ and $q=|\bq|$. The relative gradients are $\nabla_1=-\nabla_{\br}-\nabla_{\bq}$, $\nabla_2=\nabla_{\br}$ and $\nabla_3=\nabla_{\bq}$. Thus $|\nabla f|_D^2=\sum_i|\nabla_i f|^2$ is uniformly elliptic in the two relative gradients. Use the restrictions of ambient smooth compactly supported functions as the form core. The dilation direction increases all active distances strictly, so the boundary is locally a Lipschitz graph even at multiple contacts. Cutoff and local extension give $H^1(\Omega)$ as the screened form domain. Denote the completion in the gradient norm by $\cH$. All forms below are bilinear. Complex conjugation enters the norm estimates.

\lead{Resolvent estimates.} Fix $|\arg z|\le\theta<\pi$ and put $K=|k|$. The pair denominator $w^3+4w^2+9w+9$ in $w=2k$ has its roots in $\Re w<0$ by the cubic Hurwitz criterion. Also, $\Re k\ge c_\theta K$ controls every radial exponential. Write $\|f\|_z^2=\cD_{|z|}(f,\bar f)$. The identity
\begin{equation}
 \Re\big(\e^{-i\arg(z)/2}\cD_z(f,\bar f)\big)=\cos(\arg(z)/2)\|f\|_z^2
\end{equation}
and the trace bound below give a unique solution by coercivity. The load is locally holomorphic into the trace dual by exponential decay, so local operator inversion gives holomorphy of $\chi_z$ and $E_z$. For $W_z$ the face integrand $e_z\pK$ has a locally uniform integrable exponential majorant, giving holomorphy directly.
\par On face $ij$, $\dd\Sigma=\dd S_{\rm Euc}/|\nabla_{(\br,\bq)}r_{ij}|$. The denominator is $1,1,\sqrt2$ on faces 12, 13, 23, respectively. This measure pairs with the full inward derivative $N_{ij}$ in integration by parts. In the Euclidean $(\br,\bq)$ coordinates the three inward unit normals are $(\bn,0)$, $(0,\bmw)$, and $(-\mathbf h,\mathbf h)/\sqrt2$, with $\bn=\br/r$, $\bmw=\bq/q$, $\mathbf h=(\bq-\br)/|\bq-\br|$. In diffusion coordinates the corresponding dot products are vertex cosines divided by two. For this trace bound sum the three Euclidean normals, multiplying each by a linear cutoff from 1 to 0 over the first unit of its gap. This bounded field has bounded divergence. Its inward normal component at each face is at least $1-1/\sqrt2$. Indeed the dot products with the two other normals are either zero or vertex cosines divided by $\sqrt2$, and at most one angle is obtuse. Applying the divergence theorem to this field times $|f|^2$ gives
\begin{equation}
 \|f\|^2_{2,\Sigma}\le C(\|f\|_2\|\nabla f\|_2+\|f\|_2^2)
 \le C K^{-1}\|f\|_z^2\qquad(K\ge1).
\end{equation}
For gap $y=r-2$, $|F|+K^{-1}|F'|\le CK^{-1}\e^{-cKy}$. On each face the residual has two terms, each bounded by $C\e^{-cKy}$ in its own spectator gap. Hence
\begin{equation}
 \|e_z\|_{2,\Sigma}=O(K^{-1/2}),\quad \|e_z\|_{1,\Sigma}=O(K^{-1}),\quad
 \|\chi_z\|_z=O(K^{-1}),\quad \|\chi_z\|_{2,\Sigma}=O(K^{-3/2}).
\end{equation}
Consequently $E_z,W_z=O(K^{-2})$, as is the cap integral in $C_z$. The overlap then gives $c_3-\tfrac52 c_2=O(|z|^{-1})$, while $c_2,c_3=O(|z|^{-1/2})$.
\par\lead{Spectator subtraction.} Let $\Phi$ be the sum of the two smallest gaps. It is Lipschitz and equals the smaller spectator gap on a face. Put $w_M=\exp(\epsilon K\min(\Phi,M))$. Test with $w_M^2\bar\chi_z$ and rotate as above. Since $|\nabla w_M|_D\le C\epsilon K w_M$, the extra products cost at most $C(\epsilon+\epsilon^2)\|w_M\chi_z\|_z^2$. Choose $\epsilon$ small. The weighted source retains its $O(K^{-1/2})$ bound. Absorbing the extra products and taking $M\to\infty$ gives $\|w_\infty\chi_z\|_z=O(K^{-1})$ and $\|w_\infty\chi_z\|_{2,\Sigma}=O(K^{-3/2})$. Also $\|w_\infty^{-1}\|_{2,\Sigma}=O(K^{-1/2})$. Thus $\|\chi_z\|_{1,\Sigma}=O(K^{-2})$, as for the sum of the other two pairs on each selected face.
On compact annuli in the sector we can instead use a fixed small exponent. The weighted gradient and trace bounds then hold uniformly. The largest gap is at most $\Phi+2$ by the triangle inequality. Truncating the spectator integrals thus gives local uniform convergence in $L^1(\Sigma)$ and preserves holomorphy.

\lead{Contact identity.} Define $\mathcal T(f)=\int_\Sigma 2\mathcal Y(\bn)f$. Test with $\pK$ times a cutoff at large $\Phi$. The preceding exponential estimates justify removal of the cutoff on the correction side even though $\pK$ alone has infinite volume norm. Integration by parts in the pair sum gives
\begin{equation}
 W_z=\cD_z(\chi_z,\pK)=-\mathcal T(\chi_z)-E_z .
\end{equation}
For the other two pairs on face 12 the inaccessible cap at $q\in(2,4)$ is $\bn\cdot\bmw>q/4$, where $\bq=q\bmw$. The integral of $\mathcal Y(\bmw)$ over $\bn\cdot\bmw>c$ is $\pi c(1-c^2)\mathcal Y(\bn)$ by azimuthal integration. The full sphere contributes zero. Reflecting $\bq\mapsto2\bn-\bq$ interchanges the two fields and gives
\begin{equation}
 \int_{\mathcal A_{12}}(\psi_{13}+\psi_{23})\,d^3q
 =-\frac{\pi}{8}\mathcal Y(\bn)\int_2^4 q^3(4-q^2/4)F(q)\dd q .
\end{equation}
Add the overlap term, integrate with $8\mathcal Y(\bn)$ and sum the three faces. Since $\int_{S^2}\mathcal Y^2\dd\bn=4\pi/15$, this gives $C_z$. The correction adds $\mathcal T(\chi_z)$ to $C_z$ inside the overall factor $-P$, proving $c_3=P(W_z-C_z+E_z)$.

\lead{Inversion.} For $\pi/2<\theta<\pi$ run $\Gamma_{R_c}$ from infinity on the lower ray to radius $R_c>0$, along the arc from $-\theta$ to $\theta$, then out on the upper ray. Invert by
\begin{equation}
 \mathcal I[F](t)=\frac{1}{2\pi i}\int_{\Gamma_{R_c}}\e^{zt}F(z)\dd z,\qquad t>0 .
\end{equation}
A bound $O(|z|^{-\gamma})$ at infinity with $\gamma>0$ gives $O(t^{\gamma-1})$ near zero by taking $R_c=1/t$. The integral is independent of $R_c$ by contour deformation and yields real-analytic kernels by reflection and local exponential domination. Laplace transformation at $s>R_c$ gives $F(s)$ by Fubini and closing the Cauchy integral to the right. This works also for the subtracted face fields in $L^1$ and the bulk fields in $H^1_{\rm loc}$ (pair norm $O(K^{-1/2})$). The subtracted contact integral therefore commutes with inversion. To identify the initial forcing, take the inverse to vanish for $t<0$. Its distributional time derivative transforms to $z$ times the transformed field. Against a compact test $v$ the heat equation thus has right side $-\mathcal T(v)\delta_0$, with no initial disturbance before the impulse. Uniqueness follows by transformation at all real positive rates in the causal class with the stated screened pair subtraction. The subtracted traces are integrable in spectator position for every $t>0$.

For large $|z|$, the pair formula gives $c_2=18/(5k)+O(|z|^{-1})$. Thus, as $t\downarrow0$,
\[
 G_2(t)=\frac{18\sqrt{2}}{5\sqrt{\pi t}}+O(1),\qquad
 G_3(t)=\tfrac52 G_2(t)+O(1).
\]
Differentiating on the contour inserts $z$, so the derivatives of both remainders are $O(t^{-1})$.

\lead{Explicit work on the pair fields.}
On face 12 use $r$ locally for the distance from the spectator to sphere 1. Write $\bq=r\bmw$, $u=\bn\cdot\bmw$, $s=|\bq-2\bn|$, $\zeta=(r-2u)/s$, $P_2(u)=(3u^2-1)/2$. The two source terms contribute equally by $\bq\mapsto 2\bn-\bq$. Average the product with the pair sum over rotations. Differentiating $\ang \mathcal Y(\bmw)\mathcal Y(\bmw')\ena=P_2(\bmw\cdot\bmw')/15$ in the first argument at fixed second direction gives
\begin{equation}
\begin{aligned}
 PW_z&=\tfrac{27}{5}\int_2^\infty r^2\dd r
 \int_{-1}^{\min(1,r/4)}\mathcal J(F,F)\dd u,\\
 \mathcal J(f,g)&=u f'(r)[g(r)+P_2(u)g(2)+P_2(\zeta)g(s)]\\
 &\quad+\frac{f(r)}r(1-u^2)[3u g(2)-6\zeta g(s)/s] .
\end{aligned}
\end{equation}
The normalization is $P\cdot6\cdot4\cdot8\pi^2/15=27/5$. On $2<r<4$ substitute $u=(r^2+4-s^2)/(4r)$ with $2<s<r+2$ and measure $s\dd s/(2r)$.
\par\lead{Exterior.} For $r>4$ the full angular average leaves only the term with $g(s)$. In the ball of radius two about $\bq$ the pair satisfies $\nabla^2\psi=k^2\psi$. The mean over a sphere of radius $R$ is $\sinh(kR)/(kR)$ times its central value, by the radial differential equation. Apply the divergence theorem to the ball and use this mean for the gradient. Then
\begin{equation}
 (4\pi)^{-1}\int_{S^2}\bn\psi(\bq-2\bn)\dd\bn
 =-i_1(2k)\nabla\psi(\bq)/k,\qquad i_1(x)=(x\cosh x-\sinh x)/x^2.
\end{equation}
Before the factor $27/5$, the exterior is $-2i_1(2k)/k$ times
\begin{equation}
 \int_4^\infty(r^2 F'^2+6F^2)\dd r
 =-16[FF'+k^2(F'\partial_{k^2}F-F\partial_{k^2}F')]_{r=4}.
\end{equation}
Integrate the radial equation by parts, then use its derivative in $k^2$ to eliminate $\int r^2F^2$. There is no complex conjugation. The result is analytic in $k$ near zero.

\section{S2. Long-time stress tail}\label{sec:s2}
\lead{Weighted estimates.} Return to $r=|\br|$, $q=|\bq|$. Use $\rho^2=(r^2+q^2+|\br-\bq|^2)/3$ and $d=1+|\bq|$ in face 12 coordinates. Write $I(f)=\int_\om|f|^2/\rho^2$, $S(f)=2\int_\Sigma|f|^2/\rho^2$. In diffusion coordinates $y$ on the six-dimensional relative space, $\rho=|y|$. Completing the square with the dilation field $2y/\rho^2$ gives
\begin{equation}
 \cD_0(f,\bar f)=4I(f)+2S(f)+\int_\om|\nabla_y f+2fy/\rho^2|^2 .
\end{equation}
Here $y$ consists of the three center vectors after orthogonal removal of the center of mass. The outward normal on each face satisfies $y\cdot\nu=-2/\sqrt2$ and the coarea factor $\sqrt2$ converts to the spectator measure. All volume integrals use the same constant Jacobian. In the shear sector one has the stronger estimate
\begin{equation}
 \cD_0(f,\bar f)\ge10 I(f)+2S(f).
\end{equation}
Indeed simultaneous rotation generators are orthogonal to dilation and their inertia matrix is bounded by $\rho^2$ times the identity. Thus the square dominates $\rho^{-2}$ times the sum of squared rotation derivatives. The rotation generators are tangent to the contact boundary. The loads transform in the $l=2$ sector, which uniqueness and radial weighting preserve. The Casimir acts as $l(l+1)=6$ there. Integrating by parts gives the stated bound for each component.
\par\lead{An unweighted homogeneous trace.} We will need $\|f\|_{2,\Sigma}^2\le C\cD_0(f,\bar f)$. For $q\ge12$ the interval $2<r<q/3$ stays in the domain for all angles. Integrate the radial derivative from 2 to $R$ using $\int_2^\infty r^{-2}\dd r<\infty$, then average $R$ over $[q/4,q/3]$ with weight $R^2$. This yields
\begin{equation}
 |f(2\bn,\bq)|^2\le C\int_2^{q/3}|f_r|^2r^2\dd r
 +C q^{-3}\int_{q/4}^{q/3}|f|^2r^2\dd r.
\end{equation}
Integrating in $\bn,\bq$ controls the second term by $CI$. The bounded part follows from $S$. Relabel the other faces and pass to the completion.
\par\lead{Weighted solutions.} For $0\le z\le1$, the gradient difference in the excess flux gives $|e_z|\le Cd^{-5}$ by the Hessian bound along a segment of length two for large $q$. For $w_N=\min(\rho^p,N)$ and $0\le p<\sqrt{10}$, test with $w_N^2\chi_z$ to obtain
\begin{equation}
 \cD_z(w_N\chi_z,w_N\chi_z)= L_z(w_N^2\chi_z)+\int_\om|\nabla w_N|_D^2|\chi_z|^2 .
\end{equation}
The last term costs at most $p^2/10$ of the left side. The homogeneous trace bound and Riesz representation give the zero-rate solution in $\cH$. The load is bounded by $\|\rho^p e_z\|_{2,\Sigma}\|w_N\chi_z\|_{2,\Sigma}$ and the squared source norm at infinity is bounded by $C\int_1^\infty x^{2p-8}\dd x$ since $\rho\asymp d$ on each face. Thus $p<7/2$ suffices for the load, while absorption requires $p^2<10$. Multiplication by each truncated weight is legitimate by Hardy's inequality. Weak lower semicontinuity and local identification as $N\to\infty$ give
\begin{equation}
 \|\rho^p\chi_z\|_{\cH}+\|\rho^p\chi_z\|_{2,\Sigma}
 +\|\rho^{p-1}\chi_z\|_2\le C_p,\qquad 0\le p<\sqrt{10}.
\end{equation}

\lead{Expansion of the energy.} Use subscripts in square brackets for coefficients of $k^j$. For fixed $r$,
\begin{equation}
\begin{aligned}
 F_{[0]}&=-16/(3r^3),& F_{[2]}&=8/(9r)-32/(27r^3),\\
 F_{[4]}&=-2r/9+16/(81r)-352/(243r^3),&
 F_{[5]}&=a r^2+b_5F_{[0]},\quad a=16/135,\quad b_5=-64/135 .
\end{aligned}
\end{equation}
Here $F_{[1]}=F_{[3]}=0$. Use these fields in the flux formula to define $e_{[j]}$ and write $L_{[j]}$ for integration against this coefficient whenever the integral converges. In particular $e_{[4]}=O(d^{-1})$ and $e_{[5]}=O(1)$ will be paired only with weighted traces. Define $v_2\in\cH$ by
\begin{equation}
 \cD_0(v_2,f)=L_{[2]}(f)-2\int_\om\chi_0 f .
\end{equation}
This right side is bounded by the homogeneous trace, $e_{[2]}=O(d^{-3})$, and $\|\rho\chi_0\|_2<\infty$. Repeat the weighted estimate with $v_2$. Its volume term is bounded by $2\|\rho^{p+1}\chi_0\|_2\|w_N v_2/\rho\|_2$ and the face source needs $p<3/2$. Apply the estimate for $\chi_0$ with exponent $p+2$ to the first factor of the volume bound. Thus the same three estimates hold for $v_2$ when $0\le p<\sqrt{10}-2$. In particular $v_2,\chi_0\in L^2$ by taking $p=1$. Taking $p=3$ for $\chi_0$ and $p=1$ for $v_2$ in the trace estimates gives
\begin{equation}
 \int_\Sigma d|\chi_0|<\infty,\qquad \int_\Sigma |v_2|/d<\infty.
\end{equation}
\lead{Controlled substitution.} Uniformly in each closed sector set $e_*=e_z-e_0-k^2e_{[2]}$. Then
\begin{equation}
 |e_*|\le C\min(K^4/d,K^2/d^3),\qquad
 |e_*-k^4 e_{[4]}-k^5 e_{[5]}|\le CK^6d .
\end{equation}
For $Kd\le1$ expand the explicit pair field before taking the gradient difference. Its Hessian remainder after degree $j$ is bounded by $C K^{j+1}d^{j-4}$ on the remote segment, since the field is $r^{-3}$ times an analytic function of $k,kr$ and the angles. Use $j=3,5$. The compact part follows directly. For $Kd>1$ bound the exact Hessian by $Cd^{-5}$ and each retained coefficient by $Cd^{j-5}$. Thus $\|e_*\|_{2,\Sigma}=O(K^{7/2})$.
\par Put $v=\chi_0+k^2v_2$. Its residual is $\int_\Sigma e_* f-2k^4\int v_2 f$, of dual norm $O(K^3)$ by the homogeneous trace and $\|f\|_2\le C K^{-1}\|f\|_z$. Rotated coercivity gives $\|\chi_z-v\|_z=O(K^3)$. The bilinear square identity yields
\begin{equation}
 E_z-[2L_z(v)-\cD_z(v,v)]=\cD_z(\chi_z-v,\chi_z-v)=O(K^6).
\end{equation}
In $L_z(v)$ use the second remainder bound on $\chi_0$, the first on $k^2 v_2$. The only odd term through degree five is $2k^5 L_{[5]}(\chi_0)$. Since $r^2\mathcal Y(\bn)=r_xr_y$, its gradient difference on face 12 dotted with $\bn$ is $4\mathcal Y(\bn)$. Hence $L_{[5]}=2a\mathcal T+b_5L_0$. To evaluate $L_{[5]}(\chi_0)$ it suffices to take $z\downarrow0$ along the positive real axis. For $p=3$, Cauchy--Schwarz gives $\int_{\Sigma\cap\{\rho>R\}}|\chi_z|\le C R^{-3/2}$ uniformly there. On $\rho\le R$ the homogeneous trace bound and $\|\chi_z-\chi_0\|_{\cH}=O(K^2)$ give convergence. Using $W_0=0$ from below in the contact identity of Sec.~S1 gives $\mathcal T(\chi_0)=-E_0$ and hence
\begin{equation}
 [k^5]E_z=2(b_5-2a)E_0=-64E_0/45 .
\end{equation}

\lead{Expansion of the explicit work.} Use the two integrals of Sec.~S1. Set $f=-16/(3r^3)$ and $g=r^2$. On $2<r<4$ the angular integrals of $\mathcal J(f,f)$ and $\mathcal J(f,g)+\mathcal J(g,f)$, including $r^2$ but before the factor $27/5$, respectively give
\begin{equation}
 -\frac{15r^7-256r^5+1536r^3+1536r^2-24576}{576r^5},
 \qquad \frac{(16-r^2)(4r^5-23r^2+48)}{48r^2}.
\end{equation}
Their integrals are $1/9$ and $353/18$. For the exterior, inserting $f+k^5g$ into the radial boundary expression gives constant $1/12$ and fifth coefficient $-72$. The factor $-2i_1(2k)/k$ is even with constant $-4/3$, giving $-1/9$ and $96$. Including $27/5$, the steady regional terms are $3/5$ and $-3/5$. The term $b_5 f$ in $F_{[5]}$ therefore adds $2b_5(\pm3/5)=\mp128/225$ in the two regions. Only their sum vanishes. The $k$ and $k^3$ terms vanish separately. Thus
\begin{equation}
 [k^5]PW_z=\underbrace{\frac{16}{25}\frac{353}{18}-\frac{128}{225}}_{2696/225}
 +\underbrace{\frac{16}{25}\,96+\frac{128}{225}}_{13952/225}=\frac{16648}{225}.
\end{equation}
Direct substitution gives $C_0=0$, $[k^5]PC_z=-1624/75$ and $[k^5]c_2=-128/45$. Combining with $E_z$ gives $\Theta=P E_0$ and $[k^5]c_3=(4304-64\Theta)/45$. The zero-rate problem and energy normalization coincide with those of \href{https://doi.org/10.1515/tp-2026-0139}{Olszewski, Liu, and Xu (2026)} after the conversion in the End Matter. Permutation averaging preserves both form and load, so this solution lies in the symmetric space of that work, where $L_0=3L_e$. We use its weak-energy bounds. Convergence in $\cH$ identifies the screened limit without interchanging macroscopic limits.

\lead{Inversion.} Set $R_c=1/t$. Integer powers $1,z,z^2$ have zero inverse on $t>0$ by closing on the left. Integrate the expansion on the arc and the two ray segments with $|z|$ small. The $O(|z|^3)$ error contributes $O(t^{-4})$ after rescaling. The rest is exponentially small by Sec.~S1. The Hankel integral yields
\begin{equation}
 \mathcal I[k^5](t)=\frac{t^{-7/2}}{2^{5/2}\Gamma(-5/2)}
 =-\frac{15}{8\sqrt\pi\,2^{5/2}}\,t^{-7/2}.
\end{equation}
This gives the amplitudes of the Letter. Differentiation under the same contour increases the decay exponent by one, including for the remainder. Both kernels are absolutely integrable by Sec.~S1 and these tails, so $I_2(\infty)=12/5$ and $I_3(\infty)=\Theta$.

\section{S3. Density fluctuations and the stress amplitude}\label{sec:s3}
\lead{Statement and scope.} Here $a=D_0=k_{\rm B}T_{\rm bath}=1$, $v=4\pi/3$, $\phi=vn$, $\eta_s=1/(6\pi)$ and $n$ is number density. All equalities involving $n$ are coefficient identities through $n^3$ for stress and through $n^1$ for the coupling. Expand products and exponentials before taking the large-time limit. We show that
\begin{equation}
 {\cal G}(t)=\eta_s(\phi^2G_2+\phi^3G_3)
 =\frac{n^2 S_0^2\Gamma_\sigma^2}{16\pi^{3/2}(2D_c t)^{7/2}}+o(t^{-7/2}),
 \quad D_c=S_0^{-1},\quad
 \Gamma_\sigma=C_2+\frac{2\eta_\star'(n)}{nS_0}.
 \label{eq:hydro}
\end{equation}
Here $\eta_\star=\eta_s\sum_{j=2}^3\phi^j c_j(0^+)$, prime denotes $\partial_n$, $S_0=S(0^+)$ and $C_2$ multiplies $Q^2$ in the direct correlation transform. Sections~S1 and S2 give integrable short- and long-time bounds for each $G_j$, so $c_j(0^+)=\int_0^\infty G_j(t)\dd t$. These bounds do not control the time integral of the higher density orders at fixed $\phi$. Below we use the field estimates and $W_0=C_0=0$, without using the fifth-order coefficient.

\lead{Cluster averages.} Let $w(r)=\mathbf1_{r>2}$, $m=w-1$, $b=-\int m=8v$, $V=m*m$ and $\mathcal A(\br)$ be the allowed spectator region outside both exclusion balls. Write $\widehat f(\mathbf Q)=\int \e^{-i\mathbf Q\cdot\br} f(\br)\dd^3r$. To the orders needed
\[
 S(Q)=1+n\widehat m+n^2\widehat{wV},\qquad
 \widehat c(Q)=(1-1/S(Q))/n=\widehat m+n\widehat{mV},\qquad S_0=S(0).
\]
The spectator volume relative to free space is $-2b+V$. Converting the activity $\zeta$ to $n=\zeta-b\zeta^2+\cdots$ adds $2b$ to the coefficient multiplying the pair. Equivalently the following finite integrals define the coefficients directly. For symmetric observables $U,W$ starting with a pair, let $u,w_2$ denote their pair values. Define their product per unit volume by
\begin{equation}
 [U,W]=\frac{n^2}{2}\int_{r>2}u w_2(1+nV)\dd^3r+
 \frac{n^3}{6}\int_\Omega\left(U_3 W_3-\sum_{i<j}u_{ij}(w_2)_{ij}\right)\dd^3r\dd^3q .
 \label{eq:bracket}
\end{equation}
Subtract inside the integral. A contact distribution uses the exterior trace. Denote microscopic shear by $B$ with pair value $-2\mathcal Y(\bn)\delta(r-2)$ and additive triple value. Its evolution $B_s$ has pair value $f_s={\cal I}[F\mathcal Y](s)$ and triple value $\sum f_{s,ij}+X_s$ with $X_s={\cal I}[\chi_z](s)$. The overlap $V(2)=10\pi/3$ and the contact formula of Sec.~S1 give $[B,B_s]={\cal G}(s)$. In particular the pair coefficient in $[B,U_z]$ is $-16\pi F(2)/15=\eta_s v^2 c_2(z)$ for the resolvent $U_z$.

\lead{Splitting time in half.} We first prove $[B_s,B_s]={\cal G}(2s)$. For positive rates $z,l$ the weak equations give
\[
 (z-l)[U_z,U_l]=[B,U_l]-[B,U_z].
\]
Test the two equations against each other's fields with a common smooth radial cutoff of radius $R$ in relative space. Subtract the same identities on the three cylinders that exclude only the corresponding pair. The cutoff gradient terms vanish after subtraction. Products of different pairs and terms containing the correction decay exponentially by Sec.~S1. On the excluded part of a cylinder far from the origin the retained pair is itself far apart. The volume difference gives $-2b+V$, then add $2b$ times the pair identity. Division by $z-l$ gives the double Laplace transform of ${\cal G}(s+t)$. For Fubini use fixed contours with small positive radius. With a fixed small exponential weight the pair and correction have spatial $L^2$ norms $O(K^{-3/2})$ and $O(K^{-2})$ at large $K$. The corresponding short-time bounds are $O(s^{-1/4})$ and $O(1)$, with at most exponential growth at infinity. Distinct pairs use independent relative coordinates. For a pair times $X_s$ place the inverse exponential weight on the spectator integral. Thus the subtracted integrals invert in both variables, giving $[B_s,B_t]={\cal G}(s+t)$.

\lead{Response of two density waves.} Put $\rho_{\mathbf Q}=\sum_j\e^{-i\mathbf Q\cdot\mathbf x_j}$, $Q=|\mathbf Q|>0$ and $\mathbf e=\mathbf Q/Q$. The mixed response $C(\mathbf Q,s)$ pairs $B_s$ with $|\rho_{\mathbf Q}|^2-N$, a sum over pairs of $2\cos(\mathbf Q\cdot\br)$. The omitted self term couples to zero by rotational symmetry. We interpret plane waves first as even Schwartz packets supported away from zero wave number. With $o$ the resulting pair test, $p_z=F\mathcal Y$ and $d_z=(U_z)_3-p_z(\br)$, the Laplace transform of the pairing is
\[
 [U_z,\textstyle\sum o_{ij}]=\frac{n^2}{2}\int w o
 \left[(1+nV)p_z+n\int_{\mathcal A}d_z\dd^3q\right]\dd^3r .
\]
The static shear insertion is an affine derivative. For $\Lambda=r_y\partial_{r_x}$ the pair source equals $-\Lambda w$. Since $\Lambda V=2(\Lambda w)*m$ by volume-preserving shear, the contact term and the other two contacts in this formula give $-\Lambda(m+n wV)$ inside the Fourier integral, including the derivative of $V$. Thus
\[
 C(\mathbf Q,0)=n Q_x\partial_{Q_y}S(Q)
   =2 n^2 S_0^2 C_2 Q_xQ_y+O(Q^4).
\]
Here $S'(Q)=2n Q S_0^2 C_2+O(Q^3)$ follows directly from the expansion of $\widehat c$. Initial values refer to the impulse. For the dynamic term introduce the longitudinal contact stress and the two tag phases
\[
 L_{\mathbf Q}(\br)=-2(\mathbf e\cdot\bn)^2\delta(r-2)
           \int_0^1\e^{-i\theta\mathbf Q\cdot\br}\dd\theta,\qquad
 P_{\mathbf Q}=1+\e^{i\mathbf Q\cdot\br}.
\]
Multiplying the stress of this pair by the conjugate density gives the real correlation
\begin{align}
 R_z(\mathbf Q)=\frac{n^2}{2}\Re_{\rm ph}\int L_{\mathbf Q}
 \bigg\{P_{\mathbf Q}(1+nV)p_z+n\int_{\mathcal A}
 \Big[P_{\mathbf Q}d_z+\e^{i\mathbf Q\cdot\bq}(p_z+d_z)\Big]\dd^3q\bigg\}\dd^3r .
 \label{eq:Rwave}
\end{align}
Here $\Re_{\rm ph}$ averages opposite wave vectors without conjugating $z$. In the spectator phase multiplying $p_z$ replace $\int_{\mathcal A}$ by $-\int_{\mathcal A^c}$. The free spectator gives a delta at $\mathbf Q=0$, absent for the packets. This subtraction precedes the limit $Q\downarrow0$.

Integration by parts in the weak equation gives a closed diffusion term and a remainder,
\begin{align}
 (z+2Q^2/S(Q))\,\widetilde C(\mathbf Q,z)
 &=C(\mathbf Q,0)+2Q^2 R_z^\perp(\mathbf Q),\nonumber\\
 R_z^\perp&=R_z+(1/S(Q)-1)\widetilde C .
 \label{eq:waveeq}
\end{align}
Indeed the bulk Laplacian on the distinct density pair gives $-2Q^2$ times that pair. On contact 12, with the first center at the origin, $\delta(r-2)N_{12}\rho_{\mathbf Q}=Q^2 L_{\mathbf Q}$. The product rule gives the two opposite phases. For compact $o$ use the test $o(\br)\eta(\mathbf y/R)$ with $\mathbf y=\mathbf x_3-(\mathbf x_1+\mathbf x_2)/2$ and a smooth cutoff equal to one near zero. The bulk operator is $2\Delta_{\br}+(3/2)\Delta_{\mathbf y}$. Subtract the full free cylinder before removing the cutoff and restore $2b$ times the pair equation. Where the cutoff varies, the excluded spectator balls are absent for bounded $\br$ and the remaining fields are exponentially small. Sum the three equivalent tests and group by contacting pair. Schwartz tests follow by truncation. At fixed nonzero $z$ the spectator integral of $d_z$ is integrable in $\br$ by screening and the zero angular means of the free pair fields. Thus the packet identity holds pointwise away from zero. This proves $(z+2Q^2)\widetilde C=C(\mathbf Q,0)+2Q^2 R_z$. Moving the indicated multiple of $\widetilde C$ to both sides yields Eq.~\eqref{eq:waveeq}. In physical units the backward generator acting on the density is $D_0 Q_iQ_j\sigma_{ij}(\mathbf Q)/(k_{\rm B}T_{\rm bath})$ with Cauchy stress, including the ideal part. For the microscopic equation and static shear insertion see \href{https://doi.org/10.1140/epje/i2020-11993-4}{Vogel and Fuchs (2020)} and \href{https://doi.org/10.1122/1.3119084}{Fuchs and Cates (2009)}. The sign of the stress here is opposite to the pressure convention.

\lead{Cancellation at large spectator distance.} The joint limit of Eq.~\eqref{eq:waveeq} requires more than the value at $Q=0$. Extend the pair $p_z$ by zero in its core. The only nonlocal pair terms in $R_z$ come from $p_z(\bq)+p_z(\bq-\br)$ in $d_z$. Extending their spectator integrals to all space costs only a bounded region. Their integrals against $P_{\mathbf Q}$ vanish by angular symmetry. Against the spectator phase they give $P_{\mathbf Q}\widehat p_z(\mathbf Q)$, so their total contribution is
\[
 n^3\widehat p_z(\mathbf Q)\,\frac12\int L_{\mathbf Q}P_{\mathbf Q}\dd^3r
 =n^3\widehat p_z(\mathbf Q)\widehat m(\mathbf Q).
\]
For the last step integrate over the exclusion sphere. The surface integral is
$-Q^{-1}\int_{r=2}(\mathbf e\cdot\bn)\sin(\mathbf Q\cdot\br)\dd S=\widehat m$.
Since $\widetilde C=n^2\widehat p_z+O(n^3)$ and $1/S-1=-n\widehat m+O(n^2)$, this entire term cancels in $R_z^\perp$. Only compact pair integrals and the trace of $\chi_z$ remain. Before cancellation $\widehat p_z=2\Gamma_{\sigma,0}Q_xQ_y/(z+2Q^2)+O(Q^2)$ by the pair comparison below. The core integral is $O(Q^2)$ by angular symmetry. The leading term depends on $z/Q^2$, so a joint limit requires the indicated subtraction.

The trace of $\chi_z$ converges in $L^1(\Sigma)$ as $z\to0$ throughout each closed sector of Sec.~S1. Indeed the small-$K$ Hessian bound on the spectator difference gives $|e_z|\le C d^{-5}\e^{-cK\Phi}$ on each face, allowing a smaller $c$ to absorb polynomial factors. Test with the exponential weight of Sec.~S1 and use the homogeneous trace of Sec.~S2. The weighted source is uniformly bounded in $L^2(\Sigma)$, so
\[
 \|\e^{\epsilon K\Phi}\chi_z\|_z+
 \|\e^{\epsilon K\Phi}\chi_z\|_{2,\Sigma}\le C\qquad(0<K\le1).
\]
Inside $\rho<R=K^{-7/6}$ the $L^1$ trace difference is bounded by $CR^{3/2} K^2$ using Sec.~S2. Outside it, the $\chi_0$ tail is $O(R^{-3/2})$ by its weighted trace. The screened tail is $O(K^{-3/2}\e^{-cKR})$. With this choice of $R$ the three bounds are $O(K^{1/4})$, $O(K^{7/4})$ and $O(K^{-3/2}\e^{-cK^{-1/6}})$, respectively. Thus $R_z^\perp$ is bounded for all $Q$ and all sector rates, including high rates by Sec.~S1, and has a joint limit at fixed direction.

\lead{The viscosity derivative.} For this argument use $\Theta_{\rm resp}=c_3(0^+)$ as the integrated response. The unsubstituted contact formula gives $\Theta_{\rm resp}=-P[C_0+\mathcal T(\chi_0)]$ by trace convergence. We identify $\Theta_{\rm resp}$ with the steady energy $\Theta$ by Secs.~S1 and S2 after taking the screened limit.  Compute the limit by taking $Q\to0$ first at positive $z$. Then $\widetilde C(\mathbf0,z)=0$ by isotropy after spectator subtraction. In Eq.~\eqref{eq:Rwave} the expression in braces becomes
\[
 2p_z+n\left[(3V-2b)p_z+3\int_{\mathcal A}d_z\dd^3q\right].
\]
The spectator integral here is at fixed $z$. The factor $3V-2b$ includes $-(2b-V)$ from the missing spectator volume. Multiplying by $n^2/2$ is exactly the action of $nS_0\partial_n$ on the pair and triple weights in the stress correlation. At zero wave number $L_{\mathbf Q}$ is the longitudinal projection of $-2\bn\bn^T\delta(r-2)$. Its correlation with shear picks out the $xy$ and $yx$ entries equally. Hence
\[
 \lim_{Q\downarrow0}R_z^\perp=2e_xe_y\, nS_0\,\partial_n\widetilde{\cal G}(z)
 \ \longrightarrow\ 2e_xe_y\,n S_0\,\eta_\star'(n).
\]
Now put $\mathbf Q=\mathbf p/\sqrt{s}$ and $z=\xi/s$ in the inverse transform on $\Gamma_1$. The sector bound $\big|\xi+2|\mathbf p|^2\big|\ge c_\theta(|\xi|+2|\mathbf p|^2)$ also controls the double pole after expansion in $n$. Using $|C(\mathbf Q,0)|\le C Q^2$ gives $s|C(\mathbf p/\sqrt{s},s)|\le C|\mathbf p|^2$ coefficientwise. Indeed $1/S(Q)=1-n\widehat m(Q)+O(n^2)$, so the extra pole is multiplied by $|\mathbf p|^2\widehat m$. The bounds are integrable against $|\e^\xi|$ on the contour. Dominated inversion gives
\begin{equation}
 \lim_{s\to\infty}s C(\mathbf p/\sqrt{s},s)
   =2n^2 S_0^2\Gamma_\sigma p_xp_y\exp(-2D_c|\mathbf p|^2).
 \label{eq:vertex}
\end{equation}

\lead{How much stress do the density waves carry?} A mixed correlation alone does not determine an autocorrelation. To bound what it misses, consider the additive observable $H_s^*=\sum_{i<j}g_s(\br_{ij})$ with
\[
 \widehat g_s(\mathbf Q)=2\Gamma_{\sigma,0} Q_xQ_y\e^{-2sQ^2},\qquad \Gamma_{\sigma,0}=64\pi/9 .
\]
This Gaussian derivative is fixed by the pair field. For $r\ge2$ its Laplace transform is $g_z^*=-(16/9)r^{-3}(3+3kr+k^2r^2)\e^{-kr}\mathcal Y$. Direct comparison gives
\[
 p_z=\frac{9\e^{2k}}{9+18k+16k^2+8k^3}\,g_z^* .
\]
The multiplier is $1+2k^2/9+O(K^4)$. Removing $(2k^2/9)g_0^*$ from $p_z-g_z^*$ leaves an $L^2(r>2)$ remainder $O(K^{7/2})$: use $|g_z^*-g_0^*|\le C r^{-3}\min(K^2r^2,1)$ and split at $r=1/K$. The removed polynomial has zero inverse at positive times. Secs.~S1 and S2 give $\|\chi_z-\chi_0\|_2=O(K^2)$ since the mass term costs $K^{-1}$ in the $O(K^3)$ residual and $v_2\in L^2$. Inverting on the contour of radius $1/s$ gives, for $s\ge 2$,
\[
 \|\delta_s\|_2=O(s^{-11/4}),\quad \delta_s=f_s-g_s\ (r>2),\qquad
 \|X_s\|_2=O(s^{-2}),\qquad
 \|\e^{c\Phi/\sqrt{s}}X_s\|_2=O(s^{-1/2}).
\]
For the last bound invert the weighted estimate without subtraction. For $D_s=B_s-H_s^*$ the triple field is $\sum\delta_{s,ij}+X_s$. In $[D_s,D_s]$ the diagonal pair terms are $O(\|\delta_s\|_2^2)$. For two distinct pairs extend $\delta_s$ by zero in the core. Their unrestricted integral vanishes by angular symmetry, leaving the convolution with $m$ bounded by $b\|\delta_s\|_2^2$. The $X_s^2$ term is $O(s^{-4})$. Inside $\rho<s^{7/12}$ the absolute mixed integral is at most $C s^{7/8}\|\delta_s\|_2\|X_s\|_2=O(s^{-31/8})$ by the spectator volume. Outside, $\Phi\ge c\rho$ for large $\rho$. Cauchy--Schwarz with the exponential weight bounds the mixed term by $Cs^{3/4}\e^{-cs^{1/12}}\|\delta_s\|_2\|\e^{c^\prime\Phi/\sqrt{s}}X_s\|_2$, which decays faster than any power. Thus $[D_s,D_s]=o(s^{-7/2})$.

\lead{Recovering the tail.} With $\int_{\mathbf Q}=\int\dd^3Q/(2\pi)^3$, the mixed term is $\tfrac12\int_{\mathbf Q}\widehat g_s C(\mathbf Q,s)$. The subtracted spatial kernel is integrable at fixed $s>0$ by inversion with a fixed exponential weight. The missing zero mode vanishes since $\widehat g_s(0)=0$. In $[H_s^*,H_s^*]$ the diagonal term gives $n^2\int g_s^2/2$ up to $O(s^{-7})$, since $g_s=O(s^{-7/2})$ on fixed balls. The three pairs give six ordered cross terms. The only surviving factor is the Mayer bond linking their outer particles, giving $n^3\int_{\mathbf Q}\widehat m\widehat g_s^2$ up to the same core error. Using $\widehat m=-b+O(Q^2)$ costs $O(s^{-9/2})$. Thus the leading square is $n^2 S_0^2\int_{\mathbf Q}\widehat g_s^2/2$. Put $\widehat g_s^c=2\Gamma_\sigma Q_xQ_y\e^{-2D_csQ^2}$. Equation~\eqref{eq:vertex} and Gaussian domination now give
\[
 {\cal G}(2s)=2[B_s,H_s^*]-[H_s^*,H_s^*]+o(s^{-7/2})
 =\tfrac12 n^2 S_0^2\int_{\mathbf Q}(\widehat g_s^c)^2+o(s^{-7/2}).
\]
Indeed $n^2(\widehat g_s^c-\widehat g_s)^2$ starts at fourth order. Gaussian integration yields Eq.~\eqref{eq:hydro}.

\lead{Coefficients.} At $r=2x$, $0\le x\le1$, the overlap is $v(8-6x+x^3/2)$. Hence $C_2=-\int r^2 c(r)\dd^3r/6=(64\pi/15)[1+(53/16)\phi]$ since $5\int_0^1x^4(8-6x+x^3/2)\dd x=53/16$. Using $S_0=1-8\phi+\cdots$ and $\eta_\star=\eta_s[(12/5)\phi^2+\Theta\phi^3]$ gives $\Gamma_\sigma/\Gamma_{\sigma,0}=1+(83/16+\Theta/4)\phi$, pair amplitude $4/(3\sqrt{2\pi})$ and relative correction $-44+83/8+\Theta/2=-269/8+\Theta/2$. Equations (1) and (2) of the Letter restore dimensions.

\lead{Static pair amplitude.} In \href{https://doi.org/10.1063/1.480212}{Banchio, N\"agele and Bergenholtz (1999)}, $y=2Qa$, $\tau_a=\tau$, $\eta_0=\eta_s$ and $\dd S/\dd y=24\phi j_2(y)/y+O(\phi^2)$. With $t=u/\tau$, the coefficient of $\phi^2$ in $\tau_a\Delta\eta(u)/\eta_0$ in their Eq.~(53) is
\[
 \frac{36}{5\pi}\int_0^\infty y^2j_2(y)^2\e^{-t y^2/2}\dd y
 \sim\frac{36}{5\pi\,225}\frac{\Gamma(7/2)}{2}(2/t)^{7/2}
 =\frac{6}{25}\sqrt{\frac{2}{\pi}}\,t^{-7/2}.
\]
Here $j_2(y)\sim y^2/15$. The resulting $6/25$ is half the value $36/75$ quoted after their Eq.~(54). Dividing by the exact $2/3$ gives $9/25=(C_{2,0}/\Gamma_{\sigma,0})^2$.

\section{S4. Numerical inversion and the projected amplitude}\label{sec:s4}
\lead{Spatial discretization.} Denote the side lengths of the triangle by $r_e$ and its unit edge directions by $\bn_e$. For each triple of indices $a+b+c\le d$ with $b\le c$, sum
\begin{equation}
 \mathcal Y(\bn_i) R_a(r_i)
 \left[R_b(r_j)R_c(r_l)+R_c(r_j)R_b(r_l)\right],
 \quad R_a(r)=x^2 T_a(2x-1),\quad x=\frac{\ell}{\ell+r-2}
\end{equation}
over cyclic choices $(i,j,l)$ of edges, with $T_a(\cos\theta)=\cos(a\theta)$. Differentiate both factors before quadrature. Contract traceless dyads $\bn\bn^T-I/3$ and divide by 10 for the rotational average. Sorting $2\le r\le q\le s\le q+r$ gives measure $48\pi^2rqs\dd r\dd q\dd s$. Use $n$ Gauss--Legendre nodes on each unit interval in $x_r,x_q/x_r,(s-q)/r$.

On $r=2$ use 60 nodes over $-1\le u\le\min(1,q/4)$ and 96 each on $2\le q\le4$ and $q=4+2y/(1-y)$, $0<y<1$. Multiply by six for all directed contributions. For $H=K+M$ and $J_{ii}=H_{ii}^{-1/2}$ retain eigenvalues of $JHJ$ exceeding $2\times10^{-12}$ times the largest. Whitening and mass diagonalization give the denominators in the End Matter.

Here $K$ is the stiffness matrix and $M$ the mass matrix. For $d=14,16,18,20$ the values of $\ell$, $n$ and the retained dimension are $(1.25,32,363)$, $(1.60,38,491)$, $(1.15,42,664)$ and $(1.85,45,809)$. Write $\lambda_j$ for the mass eigenvalues after whitening. To invert at $t_0=4^j\le t<4t_0$ use $z=(3/t_0)[1-\sin(0.78-iu)]$ and midpoint spacing 0.10 in $u$, summing conjugate halves through $\Re z\le-36/t_0$.

\lead{Inverting the projected response in Fig.~1(b).}
Write $c_3^{(d)}$ for $c_3$ with only $E_z$ replaced by the projected energy, and $G_3^{(d)}$ for its inverse. For the unconstrained spaces above, $d=14,16,18,20$, the coefficient of $k^5$ can be isolated on the cut below the first projected pole. At $u=10^{-7}$ the estimates
\[
 -\frac{15\Im c_3^{(d)}(-2u^2+i0)}{8\sqrt{\pi}\,2^{5/2}u^5}
 \simeq -17.41883,\ -17.39202,\ -17.38851,\ -17.38844
\]
change by less than $3\times10^{-8}$ at $u=10^{-6}$. Even powers drop out. We use spherical Bessel functions and 80 decimal digits for the exterior term.

For late times put $D_d(w)=c_3^{(d)}(w/t)$ and $\beta=-1+i$. Deform the upper contour onto the upper bank of the cut to $-L$, then onto the ray $-L+\beta v$, with the conjugate path below. For $0<L<t\min_j(1/\lambda_j-1)$ this gives
\[
 t^{7/2}G_3^{(d)}(t)=\frac{t^{5/2}}{\pi}\left[
 -\int_0^L \e^{-u}\Im D_d(-u+i0)\dd u+
 \Im\int_0^\infty\beta\,\e^{-L+\beta v}D_d(-L+\beta v)\dd v\right].
\]
At $t=4096$ the pole threshold exceeds 31. Raising $L$ from 21 to 25 and the orders in $\sqrt u$, $v$ (Laguerre) and each compact coordinate from $(512,72,24)$ to $(900,112,36)$ changes the scaled result by less than $2\times10^{-12}$. Hyperbolic and modified Talbot inversions agree with it to $1.11\times10^{-6}$ and $3.51\times10^{-4}$, respectively. Add $\lceil(5/2)\log(t/4096)\rceil$ to $L$ at later times. The degree-20 result at $t=16384$ is $-17.399425$. Its proximity to $-17.40008$ does not persist.

\lead{What a small residual controls.} Write $A_j=\lim_{t\to\infty}t^{7/2}G_j(t)$ and $c=-15/(8\sqrt\pi\,2^{5/2})$. In the continuum problem the zero-rate correction satisfies
\[
 g(\chi_0)=0,\qquad g(f)=\mathcal T(f)+L_0(f).
\]
This follows from Secs.~S1 and S2 since $W_0=0$. The contact integral $\mathcal T$ contains no decay factor at large spectator distance. To see the distinction, take a shear harmonic on one pair times a fixed smooth cutoff equal to one at contact and zero beyond unit gap. Multiply by a nonnegative smooth shell in spectator distance divided by $R$, supported between 1 and 2 and nonzero in the interior. Symmetrize over pairs. As $R\to\infty$, $\mathcal T$ grows as $R^3$, the gradient norm as $R^{3/2}$, and $L_0$ tends to zero by the far-field bound in Sec.~S2. Thus a small energy error alone need not control the contact integral.

Let $V$ be a finite real space of smooth shear fields of the form above. Use complexification for nonreal $z$. For any subspace $U\subseteq V$ let $v_z\in U$ solve
\[
 \cD_z(v_z,f)=L_z(f)\quad(f\in U),\qquad
 \Theta_U=P L_0(v_0).
\]
Denote by $A_U$ the three-body tail amplitude obtained by replacing $E_z$ by $L_z(v_z)$ and retaining the exact explicit terms. The matrices here use exact integrals.

On each face the basis decays as $O(q^{-4})$ as the spectator recedes, so $g$ exists on $V$. The Taylor expansion of the \emph{combined} excess flux through degree four has remainder bounded by $C|k|^5$ uniformly in the spectator. For $|k|d\le1$ this follows from the Hessian estimate in Sec.~S2. For $|k|d>1$ use $|e_z|\le Cd^{-5}$ and $|e_{[j]}|\le Cd^{j-5}$ for $j=0,2,4$. Dominated convergence against each integrable trace gives the fifth term with remainder $o(|k|^5)$ in a closed sector. The inverse matrix is analytic in $k^2$ at zero. Neither the linear nor the third power occurs in the load. Therefore
\begin{equation}
 [k^5]P L_z(v_z)=2P L_{[5]}(v_0)
 =-\frac{64}{45}\Theta_U+4aP g(v_0),\qquad a=\frac{16}{135}.
 \label{eq:momentdefect}
\end{equation}
Inverting as in Sec.~S2 gives
\begin{equation}
 A_U-A_3=4acP g(v_0)-\frac{A_2}2 P\|L_0-\cD_0(v_0,\cdot)\|_{\cH^*}^2.
 \label{eq:taildefect}
\end{equation}
Here $-64c/45=A_2/2$. The residual norm is over the full energy space. Testing only on $U$ would give zero.

\lead{Enforcing the contact identity.} For $U=V\cap\ker g$ the first term vanishes. By energy projection, every $w\in U$ gives
\[
0\le A_3-A_U=\tfrac12 A_2(\Theta-\Theta_U)
\le\tfrac12 A_2\big\{\Theta-P[2L_0(w)-\cD_0(w,w)]\big\}.
\]
At $\ell=2$ the coordinate is $2/r$. For a degree-20 trial $w_*$ rounded to multiples of $2^{-54}$, subtract $g(w_*)w_b/g(w_b)$ with $w_b$ the constant polynomial mode. Here $144<Pg(w_b)<145$. Integrating the resulting Laurent polynomials in the sorted edge lengths gives $P[2L_0(w)-\cD_0(w,w)]>1.8266964036981$ (integer coefficients and interval arithmetic in \texttt{main/constraint}). The upper bound on $\Theta$ in the End Matter then gives $A_3-A_U<5.14\times10^{-6}$. This bound applies only to the constrained tail amplitude. Figure~1(b) uses the unconstrained inversion.

\section{S5. Stress accumulated at fixed time}\label{sec:s5}
\lead{Long waves at fixed time.} Keep $t>0$ fixed, with the units and density conventions of Sec.~S3. Let $\mathbf e$ be fixed with $e_xe_y\ne0$. Use Eq.~\eqref{eq:waveeq} on the fixed contour $\Gamma_1$. After cancellation of the term $n^3\widehat m\widehat p_z$, the integrals over pair fields are compact. For the remaining trace the fixed exponential weight of Sec.~S1 bounds its second spectator moment uniformly on this contour. Opposite phases remove linear terms. The value at $Q=0$ derived for positive $z$ in Sec.~S3 extends by analyticity, giving
\[
 R_z^\perp(\mathbf Q)=2 e_x e_y\, nS_0\,\partial_n\widetilde{\cal G}(z)+O(Q^2).
\]
Inverting after division by $2n^2Q_xQ_y$ is legitimate. The reciprocal of the left multiplier in Eq.~\eqref{eq:waveeq} is $1/z+O(Q^2/|z|^2)$ on $\Gamma_1$. The error is bounded by $C Q^2/|z|$ before multiplication by $\e^{zt}$. Thus, writing $I(t)=\int_0^t{\cal G}(s)\dd s$,
\begin{equation}
 \frac{C(\mathbf Q,t)}{2n^2 S_0^2 Q_xQ_y}
 =C_2+\frac{2}{nS_0}\partial_n I(t)+O_t(Q^2).
 \label{eq:fixedtime}
\end{equation}
All normalized identities retain the constant and linear terms in $n$ only. The error need not be uniform at late times. Divide by the initial correlation and insert $I=\eta_s(\phi^2 I_2+\phi^3 I_3)$. Write $X=X(0,t)$ in this section. The two coefficients of the ratio in powers of $\phi$ are
\begin{equation}
 X=1+\tfrac5{18}I_2,\qquad B(0,t)=\tfrac{125}{96}I_2+\tfrac5{12}I_3 .
 \label{eq:fixedcoeff}
\end{equation}
Replacing $\partial_n I$ by $2 I/n$ would reduce $B(0,t)$ by $5I_3/36$. This is a specified transient alternative. Its termwise long-time limit replaces $\eta_\star'$ by $2\eta_\star/n$.

The remainder is for fixed $t$. A term proportional to $Q^2\exp(-c Q^2 t)$ vanishes at each fixed time yet has a finite integral up to $t=x/(2Q^2)$. Section~S3 therefore treats the joint limit separately.

\lead{A position observable.} By reversibility place contact 12 at time zero, with unit normal $\bn_0$ and midpoint at the origin. For a final separation $\mathbf r$ define
\[
 T_Q(\mathbf r)=\frac{15}{Q^2}j_2(Qr)P_2(\bn_0\cdot\hat{\mathbf r}),\qquad
 T_0(\mathbf r)=\tfrac12[3(\bn_0\cdot\mathbf r)^2-r^2].
\]
Here $j_2$ is the spherical Bessel function of order two and $P_2(x)=(3x^2-1)/2$. The mean of $\mathcal Y(\bn_0)\cos(\mathbf Q\cdot\br)$ under a common rotation of $\bn_0,\br$ is $-Q_xQ_y T_Q(\br)/15$. The factor $-2$ in the shear source and the factor 2 in the distinct density pair give $C_{2,0}=64\pi/15$ in the initial pair normalization. Set $M_Q=\sum_{i<j}T_Q(\br_{ij})$. A reference system (star) reflects only pair 12 and lets the spectator diffuse freely. Let $\mathbf y$ be its initial position and $U$ the union of radius-two balls about $\pm\bn_0$. With $v=4\pi/3$ the terminal observables are
\begin{equation}
 X=\tfrac14\mathbb E T_0(\br_{12}^*),\qquad
 J_Q=\frac{1}{4v}\int_{U^c}\mathbb E(M_Q-M_Q^*)\dd^3y,\qquad J=J_0 .
 \label{eq:positions}
\end{equation}
The pair factor follows from $T_0(2\bn_0)=4$. The subtraction in $J_Q$ makes the terminal difference zero until the first encounter with particle 3 under common driving.

\lead{Restoring the excluded volume.} In Eq.~\eqref{eq:bracket} select one initial contact. The reference term 12 cancels the isolated pair in the integral. Integrate its other two terms over all initial $\mathbf y$ at nonzero wave number, first using the packets in Sec.~S3. The unrestricted translation contributes zero, so subtract their integral over $U$ before sending $Q$ to zero. The reference center of mass of 12 and the spectator have independent isotropic increments. The two terms then have mean $2T_0(\mathbf y)+2X$. Slicing along $\bn_0$ with squared section radius $h(z)=4-(z-1)^2$ for $0<z<3$ gives
\[
 |U|=\tfrac{27}2 v,\qquad
 \int_U T_0(\mathbf y)\dd^3y
 =2\pi\int_0^3 [z^2 h(z)-h(z)^2/4]\dd z=\tfrac{135}8 v.
\]
Consequently the expansion of $C/(2n^2 C_{2,0}Q_xQ_y)$ in the limit is
\[
 X+\phi\left[\tfrac52 X+J-\tfrac{27}4 X-\tfrac{135}{16}\right].
\]
Its initial value is $1-203\phi/16$ to this order, as also follows from $S_0^2 C_2/C_{2,0}$. Taking the ratio and using Eq.~\eqref{eq:fixedcoeff} gives
\begin{equation}
 B(0,t)=J+\tfrac{135}{16}(X-1),\qquad J=\tfrac5{12}(I_3-\tfrac52I_2).
 \label{eq:connectedmoment}
\end{equation}

\lead{Control at infinity.} Choose a smooth bounded $f$ with $f'(2)=1$, $0\le f'\le1$ and $f'$ compactly supported. The inward derivative $N_{ij}$ of $\sum f(r_{ij})$ on contact $ij$ is at least 1. Its own term gives 2 and at most one of the other two projections is negative. The gradient and Laplacian are bounded. It\^o's formula and the exponential martingale bound thus give a sub-Gaussian tail for total contact local time on a fixed interval, uniformly in the start. The same holds for maximal displacement in both systems. For initial spectator gap $y$ the probability of a spectator encounter is at most $C_t\e^{-c_t y^2}$. With $|T_Q|\le C r^2$, Cauchy--Schwarz gives an integrable polynomial times this Gaussian with a smaller exponent. This justifies the limit in Eq.~\eqref{eq:positions} and a finite second moment for the weighted difference with an exponential proposal.

\lead{Brownian trajectories.} At each step draw independent Gaussian displacements of covariance $2\Delta t\,I$ for each center. Advance to first contact, reflect the relative normal displacement specularly, then complete the step, resolving all further collisions. With approach speed $w$ in displacement units at fraction $f$ of a step, each sphere receives a normal displacement correction $\Delta L=w(1-f)$. The gap regulator is $2\Delta L$.

Use symmetry to put the initial spectator in the half nearer sphere 1. Draw the distance $r=2+y$ to that sphere with exponential gap density $p(y)$ and uniform cosine in $[-1,1/r]$ relative to $\bn_0$. The two halves have volume weight $4\pi r(r+1)/p(y)$. Use common Gaussian flights in the two systems in Eq.~\eqref{eq:positions}, with the pair and triple estimates on the same paths. We report raw endpoint estimates. As a check, we also subtract the stepwise change in $M_0-M_0^*$ along tentative free flights from the current positions. Harmonicity of $T_0$ gives this control zero conditional mean.

\lead{Fixed-time test.} At $t=0.29$ we sampled relative coordinates (mean gap 1.1) and then independently sampled absolute coordinates (mean gap 0.96). Add a base estimate at $h=0.4/320$ and independent paired changes to $h/4$ and $h/16$, summing four fine increments on the coarser grid. Sum the three covariance matrices for $(X,J)$. The levels used 120, 80 and 64 batches.

At $t=0.29$ the samples give $J=-0.3341\pm0.0151$ and $-0.3793\pm0.0123$ against $-0.3561$, evaluated with the degree-20 projection of Sec.~S4. Between degrees 14 and 20 the predicted $B(0,0.29)$ varies by less than $2\times10^{-6}$. The resulting $B(0,t)$ values are $4.145\pm0.017$ and $4.099\pm0.014$, compared with $4.118$ from the derivative and $3.574$ from the transient alternative. The last paired change in $B$ in relative coordinates was $0.0047\pm0.0036$. Transforming identical Gaussian flights between coordinate systems gave agreement within $3\times10^{-11}$ on 2048 starts. The estimates of $B$ and $J$ differ by 2.13 and 2.32 combined sampling errors, respectively. Inverse-variance averaging of $B$ gives $4.117\pm0.011$. Both methods share a collision rule and could share a step bias.

\section{S6. Mixed response at finite wave number}\label{sec:s6}
\lead{Normalization.} Let $p=Qa>0$, $x=2p^2t$ and $e_xe_y\ne0$. In the units of Sec.~S3 write
\[
 \frac{C(\mathbf Q,t)}{C(\mathbf Q,0)}
 =X(p,t)+\phi B(p,t)+O(\phi^2),\qquad
 h_p=\frac{15j_2(2p)}{4p^2}.
\]
Here $j_\ell$ is the spherical Bessel function of the first kind. Take $h_p\ne0$. The affine derivative in Sec.~S3 gives $C(\mathbf Q,0)/(e_xe_y)=n^2(a_p+n d_p)$ through cubic order, where
\[
 a_p=32\pi j_2(2p),\qquad
 d_p=-4\pi p\int_2^4 q^3 V(q)j_1(pq)\dd q,\qquad
 V(q)=\frac{\pi}{12}(8+q)(4-q)^2 \quad (2\le q\le4).
\]
We retain the free diffusion multiplier $\lambda_p=z+2p^2$ in
$\lambda_p\widetilde C=C(\mathbf Q,0)+2p^2R_z$. Define
\[
 H(r)=\frac{j_2(pr)}{p^2},\quad A=H'(2),\quad
 u_p=-16\pi A F(2),\qquad
 \widetilde X=\frac{a_p+2p^2u_p}{a_p\lambda_p}.
\]
Here $F$ is evaluated at $z$. The pair term $u_p$ follows by projecting the inward derivative of the cosine onto shear. Indeed
$15\langle\mathcal Y(\mathbf e)\cos(p\mathbf e\cdot\br)\rangle_{\mathbf e}
=-15p^2 H(r)\mathcal Y(\hat{\br})$ for a uniform direction $\mathbf e$.

\lead{The excluded cap.} Write $\psi_f(\br)=f(r)\mathcal Y(\hat{\br})$,
$e_f=\bn\cdot[\nabla\psi_f(\bq)-\nabla\psi_f(\bq-2\bn)]$ on face 12 and
$L[f](w)=\int_\Sigma e_f w\dd\Sigma$ by relabeling. The inward derivative of $\sum_{i<j}\psi_H(\br_{ij})$ on this face is $2A\mathcal Y(\bn)+e_H$. Thus the two phases in Eq.~\eqref{eq:Rwave} together give this derivative times $-15/2$ in the cubic coefficient of $R_z/(e_xe_y)$ on the selected face. The factor $1/2$ is the pair weight. For $\psi_{ij}=\psi_F(\br_{ij})$ extend $F$ by zero in the core and keep $H$ smooth through it. Unrestricted spectator integration gives $\widehat m(p)a_p\widetilde X$ as in Sec.~S3. Excluding the union $\mathcal A^c$ of the two balls adds the integral over that union and $r=2$ of
\[
 \tfrac{15}2\big[(\psi_{13}+\psi_{23})(2A\mathcal Y(\bn)+e_H)+\psi_{12}e_H\big].
\]
Reflection $\bq\mapsto2\bn-\bq$ doubles the $\psi_{13}$ term and the first gradient in $\psi_{12}e_H$. This gradient integrates to zero on $q<2$ by oddness. Both integrals now run over $2<q<4$, $u=\bn\cdot\bmw>q/4$. Put $s=|\bq-2\bn|$, $\nu=(qu-2)/s$, $c=(q-2u)/s$. Using $15\langle\mathcal Y(\bn)\mathcal Y(\bmw)\rangle=P_2(u)$ under common rotation, with $P_2(u)=(3u^2-1)/2$, and differentiating the second factor for a gradient gives $32\pi^2 I_p[F]$, with
\begin{align*}
 I_p[F]&=\int_2^4 q^2\dd q\int_{q/4}^1\dd u\,
 \bigg\{F(2)\left[uP_2(u)H'(q)+3u(1-u^2)\frac{H(q)}q\right]\\
 &\quad+F(q)\left[2A P_2(u)+uH'(q)-\nu P_2(c)H'(s)
                 -3c(u-\nu c)\frac{H(s)}s\right]\bigg\}.
\end{align*}

\lead{Separating the three-body field.} The remaining trace has three equivalent faces. In the cubic coefficient of $R_z/(e_xe_y)$ it contributes $-2\int_\Sigma g_p\chi_z\dd\Sigma$, where
\[
 g_p=\tfrac54[2A\mathcal Y(\bn)+e_H],\qquad
 \int_\Sigma g_p w\dd\Sigma=\tfrac54\{A\mathcal T(w)+L[H](w)\}.
\]
The factor $5/4$ distributes $15/2$ over three faces and the prefactor 2. In particular $g_0=\mathcal Y(\bn)$, since $H\to r^2/15$ and $e_{r^2/15}=4\mathcal Y(\bn)/15$. Combining the overlap $V(2)=5v/2$, the cap and the unrestricted integral, then expanding the initial denominator, gives
\begin{equation}
 \begin{aligned}
 \widetilde B_{\rm exp}
 &=\frac{2p^2}{v a_p\lambda_p}
 \left[\left(\frac{5v}{2}-\frac{d_p}{a_p}\right)u_p+
       32\pi^2 I_p[F]+\widehat m(p)a_p\widetilde X\right],\\
 \widetilde V_\chi&=-\frac{2P}{\lambda_p}\int_\Sigma g_p\chi_z\dd\Sigma,
 \qquad B=B_{\rm exp}+\frac{5}{12h_p}V_\chi .
 \end{aligned}
 \label{eq:finitewave}
\end{equation}
Here $\widehat m(p)=-16\pi j_1(2p)/p$ and $2p^2/(v a_p P)=5/(12h_p)$. The factor $1/\lambda_p$ convolves the trace with $\exp(-2p^2t)$ in time.

For the projected finite-wave estimate in Sec.~S10 we split
$A\mathcal T+L[H]=(A+2/15)\mathcal T+L[H-r^2/15]$
and evaluate the constant trace by $\mathcal T(\chi_z)=-W_z-L_z(\chi_z)$ (Sec.~S1) before substituting the unconstrained degree-20 field of Sec.~S4. This enforces the identity at the level of the approximation and supplies no independent test of it.

\section{S7. Wave corrections through cubic order}\label{sec:s7}
At fixed $x>0$, let $\mathcal I_y$ invert a Laplace transform in $y$ at $x$. With the contact term $H_3$ derived below, we obtain
\[
 \e^x B=\frac{25}{8}+\frac5{12}\Theta-\frac{40}3 x
       +p^2\left(C_B+\frac{1912}{189}x\right)-\frac{25}{24}p^3\e^x\mathcal I_y\!\left[\frac{H_3(y)}{1+y}\right]+O_x(p^{3+\beta}),
 \quad 0<\beta<1/2 .
\]
The compact terms can be expanded directly. The third sphere at distances of order $1/p$ requires a separate calculation. Throughout, expand in density first.
\lead{Explicit terms at fixed $x$.} Set $\epsilon=p^2$, $y=z/(2\epsilon)$ and $x=2\epsilon t>0$. Thus $k^2=\epsilon y$. Write $\mathcal U_p=2\epsilon u_p/a_p$. On the cap, insert $H(r)=r^2/15-\epsilon r^4/210+O(\epsilon^2)$ and $F=F_{[0]}+\epsilon y F_{[2]}+O(\epsilon^2|y|^2)$ from Sec.~S2. Integrating first in $u$ and then in $q$ in Sec.~S6 gives, through first order in $\epsilon$,
\begin{align*}
 I_p[F]&=-\tfrac{56}{45}+\epsilon\left(\tfrac{12641}{9450}+\tfrac{1648}{2025}y\right),
 &\frac{d_p}{v a_p}&=-\tfrac{203}{16}+\tfrac{1809}{280}\epsilon,\\
 \mathcal U_p&=\tfrac23-\epsilon\left(\tfrac4{21}+\tfrac8{27}y\right),
 &\frac{\widehat m(p)}v&=-8+\tfrac{16}5\epsilon .
\end{align*}
The transform in $x$ of $X$ is $(1+\mathcal U_p)/(1+y)$. For $B_{\rm exp}$, Eq.~\eqref{eq:finitewave} gives
\[
 2\epsilon\widetilde B_{\rm exp}(p,2\epsilon y)
 =\frac{\tfrac{25}8+\epsilon(\tfrac7{90}y-\tfrac{563}{336})}{1+y}
 +\frac{-\tfrac{40}3+\epsilon(\tfrac{64}{27}y+\tfrac{48}7)}{(1+y)^2}
 +O\big(\epsilon^2(1+|y|)^2\big).
\]
The second fraction comes from the unrestricted spectator. The estimate holds on a fixed inversion contour in $y$. For $\epsilon|y|\le1$ it follows from the compact Taylor remainders and for $\epsilon|y|>1$ from boundedness of $F$ on the cap in the sector. Exponential decay along the rays permits termwise inversion. At $x>0$ a constant transform contributes zero, while $y/(1+y)^2$ gives $(1-x)\e^{-x}$. Hence
\begin{equation}
 \begin{aligned}
 \e^x X&=\tfrac53+\tfrac{20}{189}p^2+O_x(p^4),\\
 \e^x B_{\rm exp}&=\tfrac{25}8-\tfrac{40}3 x+
 p^2\left(\tfrac{9329}{15120}+\tfrac{848}{189}x\right)+O_x(p^4).
 \end{aligned}
 \label{eq:finiteexplicit}
\end{equation}

\lead{The contact term.} Put $D(z)=-P\mathcal T(\chi_z)=P(W_z+E_z)$, $d_*=D'(0)$, so $D(z)=\Theta+d_*z+O(|z|^2)$ by Secs.~S1 and S2. On each face let $\mathbf y$ be the third center relative to the pair midpoint, $s=|\mathbf y|$, and write
\[
 e[U]=\bn\cdot[\nabla U(\mathbf y+\bn)-\nabla U(\mathbf y-\bn)],\qquad
 U_p(\mathbf y)=p^{-2}j_2(ps)\mathcal Y(\hat{\mathbf y}),\quad U_0=y_xy_y/15 .
\]
Set $J_p^*=U_p-U_0$, $T=-s^2y_xy_y/210=\lim J_p^*/p^2$, and
$M=\lim_{R\to\infty}\int_\Sigma\eta(s/R)e[T]\chi_0\dd\Sigma$, with any smooth compactly supported $\eta$ equal to one near zero. For $x=2p^2t>0$ fixed and $0<\beta<1/2$ we obtain
\begin{equation}
 \begin{aligned}\e^x V_\chi(t)&=\Theta+p^2\left[-2d_*-\frac8{21}\Theta-\frac{5P}2M+
 \frac{256}{175}-\frac{608}{45}(1-x)\right]\\
 &\quad-\frac52p^3\e^x\mathcal I_y\!\left[\frac{H_3(y)}{1+y}\right]+O_x(p^{3+\beta}).\end{aligned}
 \label{eq:traceasym}
\end{equation}
The last two quadratic terms come from large spectator distances. A Taylor expansion at fixed distance misses both.

\lead{Resolving the next power.}
Set $y=z/(2p^2)$, $\lambda=\sqrt y$, $\sigma=\sqrt{y+3/4}$, $\nu=p\sigma$ and $\delta=p+|k|$. Let $p,K=|k|\to0$ in the closed sector of Sec.~S1. The roots have positive real parts and $\Re\nu\ge c_\theta\delta$. For $0<\beta<1/2$ we obtain
\[
 P\int_\Sigma e[J_p^*]\chi_z
 =p^2P[M+\mathcal K(\lambda)]+p^3 H_3(y)+O(\delta^{3+\beta}),
\]
\[
 H_3(y)=\sigma\left(\frac92-\frac{2\Theta}5-\frac{128y}{15(1+y)}\right)+\frac{256}{15}yJ_3(y).
\]
We derive the coefficients below. Only the degree-zero radial solution has a term linear in its screening rate.

\lead{Screened test fields.} In each pair's coordinates $(\br,\mathbf y)$ the generator is $L=2\Delta_{\br}+(3/2)\Delta_{\mathbf y}$. Set $r=|\br|$, $\bn=\br/r$ and decompose $b=2\bn^T\nabla^2 J_p^*\bn/p^2=b_0+b_2$ by angular degree in $\bn$. Then $p^2 b_0=-(2/3)j_2(ps)\mathcal Y(\hat{\mathbf y})$. For a pair $i$ use
\[
 R_0(r;q)=\frac{2\e^{-q(r-2)}}{r(1+2q)},\quad R_2(r;q)=-\tfrac12 F(r)\big|_{k=q},
\]
\[
 W_i=p^2\sum_{\ell=0,2} b_\ell R_\ell(r;\nu)
   +\tfrac4{15}\mathcal Y(\bn)[R_2(r;\nu)-R_2(r;k)] .
\]
Here $(z-L)W_i=0$. Indeed $U_p$ is an angular average of plane waves, while $2\bn^T\nabla^2U_0\bn=4\mathcal Y(\bn)/15$ is independent of $\mathbf y$. Both $R_\ell$ have $-2\partial_rR_\ell(2;q)=1$. Thus $-N_i W_i=p^2 b$ on its own face. With $W=\sum_i W_i$, Green's identity and the screening in Sec.~S1 give
\[
 \int_\Sigma e[J_p^*]\chi_z
 =\int_\Sigma e_z W
  +\sum_j\int_{\Sigma_j}\chi_z\left(e[J_p^*]-p^2b+N_j\sum_{i\ne j}W_i\right).
\]
At bounded distances $W_i=p^2 W_i^T+(4/45)p^2\nu Y_i+O(\delta^4)$, where $Y_i=y_{ix}y_{iy}$, and $W_i^T$ is the summand of $W^T$ below. The first term of $R_0$ beyond $2/r$ is $-2\nu$.

\lead{Terms containing $\chi_z$.} The trace bound of Sec.~S2 with weight three gives the first estimate below. We have $\int_\Sigma s^{1+\beta}|\chi_0|<\infty$ and $\|\chi_z-\chi_0\|_{1,\Sigma}=O(|k|^{1+\beta})$. For the second bound split at $R=|k|^{-1}\log^2(2/|k|)$. Outside, use Sec.~S3 for $\chi_z$ and the weighted trace for $\chi_0$. Inside, the term $k^2v_2$ of Sec.~S2 costs $O(|k|^2R^{1/2})$ by its weight of power one, and the residual costs $O(|k|^3R^{3/2})$. Centered differencing gives $e[J_p^*]-p^2 b=p^2(e[T]-b_T)+O(p^2\min(1,p^2s^2))$, with $b_T=2\bn^T\nabla^2T\bn$. On face $j\ne i$, $r_i\asymp s$ at large $s$. There $N_j W_i=O(\delta^2)$, with remainder after its two displayed orders bounded by $C\delta^4s^2$ for $\delta s\le1$ and $C\delta^2(1+\delta s)$ otherwise. Indeed for $j'=0,1$ and $\delta s\le1$ the derivatives of order $j'$ of $p^2(b_\ell-b_{\ell,T})$ and $R_0-2/r+2\nu$ are respectively $O(p^4s^{4-j'})$ and $O(\delta^2s^{1-j'})$. The degree-two radial function has only a quadratic change through degree three by Sec.~S2. For $\delta s>1$ differentiate the bounded oscillatory factors and the radial functions directly. Both remainder bounds are at most $C\delta^{3+\beta}s^{1+\beta}$. First replace $\chi_z$ by $\chi_0$ against the bounded $O(\delta^2)$ weights, then integrate the remainders against $\chi_0$. Since $\sum_i Y_i=\tfrac34\sum_i r_{ix}r_{iy}$, $N_j\sum_iY_i=9\mathcal Y(\bn_j)$ and $N_j Y_j=0$. The cubic part of this trace contribution after multiplication by $P$ is $-2p^2\nu\Theta/5$ by the steady contact identity.

\lead{Local terms in the load.} In $\int_\Sigma e_z W$ integrate angles first. The local orders are $p^2\int_\Sigma e_0 W^T$ and $(4/45)p^2\nu\int_\Sigma e_0\sum_iY_i$. On face $j$, $\sum_iY_i=(9/2)\mathcal Y(\bn)+(3/2)s^2\mathcal Y(\hat{\mathbf y})$. At $s>3$ the angular integral of $e_0\sum_iY_i$ vanishes since the exterior harmonic in $e_0$ has spectator degrees at least four. For the remaining integral reflect the second gradient onto the first and use $r_+=|\mathbf y+\bn|$, $S=s^2$. Average under common rotations with $15\langle\mathcal Y(\mathbf a)\mathcal Y(\mathbf b)\rangle=P_2(\mathbf a\cdot\mathbf b)$ for unit vectors before differentiating. Integration over $(r_+^2+2)/2<S<9$ gives, writing $r=r_+$,
\[
 P\int_\Sigma e_0\sum_iY_i
 =-\frac{144}5\int_2^4
 \left(\frac{603r^2}{1024}-\frac{621}{32}+\frac{234}{r^2}-\frac{1368}{r^4}+\frac{2880}{r^6}\right)\dd r
 =\frac{405}8.
\]
This gives $9p^2\nu/2$. Together the local quadratic terms give $p^2M$ by the surface formula below.

\lead{Distant terms in the load.} On each face set $f_z(\mathbf y)=F(s)\mathcal Y(\hat{\mathbf y})$, $h_z=2\bn^T\nabla^2 f_z\bn$ and let $\gamma(s)$ rise smoothly from zero at 8 to one at 10. The nonlocal terms, before multiplication by $P$, are
\[
 \int_\Sigma \gamma h_z
 \left[p^2\bar b-2\nu p^2 b_0
   -\frac8{3s}\e^{-\nu s}j_2(ps/2)\mathcal Y(\hat{\mathbf y})\right],
 \qquad \bar b=b_0+b_2/3.
\]
Here the first two terms come from the same face and the last from the other two. Their local Taylor terms integrate to zero against $h_0$, a fourth derivative of $1/s$ of angular degree four.

For details, on $s>8$ we have $e_z=O(s^{-5})$ and $e_z-h_z=O(s^{-7})$. Subtraction of the respective zero-rate values gains a factor $\min(1,|k|^2s^2)$ by Sec.~S2. On its own face $W_j=p^2\bar b-2\nu p^2 b_0-p^2F_{[2]}(2)\mathcal Y(\bn)/10+O(\delta^2\min(1,p^2s^2)+\delta^4)$. The last local term uses $e_0$ with error $O(\delta^4\log(2/\delta))$. For the remainder and for replacing $e_z-\gamma h_z$ and its test by their local orders, the error has the same bound by $|b_\ell|\le Cs^2$ and $\delta^2\int_8^\infty s^{-3}\min(1,\delta^2s^2)\dd s=O(\delta^4\log(2/\delta))$.

On the other faces the degree-two radial terms are $O(s^{-3})$ for $\delta s>1$ and their remainder is $O(\delta^4s)$ for $\delta s\le1$. Their local terms are $O(\delta^2/s)$. For degree zero, replace $r_i$ by $s$ and $\mathbf y_i$ by $-\mathbf y/2$ in the two terms $p^2 b_0 R_0$, giving the last distant term up to the factor $\e^{2\nu}/(1+2\nu)=1+O(\delta^2)$. This factor costs $O(\delta^4)$ after integration. Since $r_i=|\mathbf y\pm\bn|$ and $\mathbf y_i=-\mathbf y/2\pm3\bn/2$, the error from these bounded displacements obeys the gradient bounds above by integration along the segment. Its quadratic and cubic coefficients grow at most as $1$ and $s$, respectively. Integration against $e_z$ thus costs $O(\delta^4\log(2/\delta))$ beyond the local terms, splitting at $s=1/\delta$. The difference $e_z-\gamma h_z$ for the last distant term is controlled as on the same face.

\lead{The cubic term at large distances.} In the last two terms of the distant integral the angular mean of $h_z$ in $\bn$ is $(2/3)k^2 f_z$ away from the origin. One may extend the radial integral down to zero at cost $O(\delta^4)$ using $j_2(a)=O(a^2)$ there. Use $F(s)=-(16/9)(3+3ks+k^2s^2)\e^{-ks}s^{-3}[1+O(k^2)]$. The integral of this leading radial field against $s^2j_2(ps)$ is $-16/[9(1+\lambda^2)]$ by the transform of $\partial_x\partial_y(\e^{-ks}/s)$. The three faces give angle factor $3(16\pi)(4\pi/15)$. After multiplication by $P$ the same face contributes $-(128/15)p^2\nu\,y/(1+y)$ and the other faces give $(256/15)p^3yJ_3(y)$ with
\begin{align*}
 J_3(y)&=\int_0^\infty(3+3\lambda u+\lambda^2u^2)\e^{-(\lambda+\sigma)u}
       \frac{j_2(u/2)}{u^2}\dd u\\
 &=\frac1{64}\int_{-1}^1(1-w^2)^2
 \left(\frac3D+\frac{3\lambda}{D^2}+\frac{2y}{D^3}\right)\dd w,\quad
 D=\lambda+\sigma-iw/2 .
\end{align*}
The second form follows from the plane-wave integral for $j_2$.

\lead{The distant quadratic term.} For the remaining $p^2\bar b$ term, put $\lambda=k/p$, $\mathbf u=p\mathbf y$, $u=|\mathbf u|$, $S=-(16/9)\partial_{u_x}\partial_{u_y}(\e^{-\lambda u}/u)$ and $J=U_1(\mathbf u)-U_0(\mathbf u)$. Then $f_z(\mathbf y)=p^3 S[1+O(K^2)]$. After scaling, the leading term from three faces with $\dd\Sigma=4\dd\bn\dd^3y$ is
\[
 \mathcal K(\lambda)=48\pi\int_{\R^3}
 \left(\frac{52}{135}\Delta S\Delta J+\frac8{45}\nabla^2 S:\nabla^2 J\right)\dd^3u
 =\frac{1024\pi^2}{45}\left(\frac{76}{135}\frac{\lambda^2}{1+\lambda^2}-\frac{32}{525}\right).
\]
The first equality uses $\langle n_i n_j n_k n_l\rangle=(\delta_{ij}\delta_{kl}+\delta_{ik}\delta_{jl}+\delta_{il}\delta_{jk})/15$. Integrate angles first. Removing $\gamma(u/p)$ costs $O(p^2+K^2)$ since the leading angular product vanishes and the remaining integrand for $u<10p$ is $O((1+|\lambda|^2)/u)$. For $\Re\lambda>0$, $\Delta S=\lambda^2 S$ off zero and $\Delta J=-U_1$. The angular mean of $\partial_{u_x}\partial_{u_y}U_1$ is $j_0(u)/15$, giving $\int\Delta S\Delta J=(64\pi/135)\lambda^2/(1+\lambda^2)$ by two integrations by parts. The difference of the Hessian and Laplacian integrals is the inner flux of $(\nabla^2 S-\Delta S\,I)\nabla J$. Inserting $S\sim-16u^{-3}\mathcal Y/3$ and $J\sim-u^4\mathcal Y/210$ gives $-24(16/630)(4\pi/15)$. In the closed sector $|1+\lambda^2|\ge c_\theta(1+|\lambda|^2)$, so the prefactor error in $f_z$ costs $O(K^2)$ uniformly in $K/p$.

\lead{Inversion.} The angular integral gives $|J_3|\le C_\theta/(1+|\lambda|)$, hence $|H_3|\le C_\theta(1+|\lambda|)$. In Eq.~\eqref{eq:finitewave} use $A=4/15-16p^2/105+O(p^4)$ and $\lambda^2/(1+\lambda^2)=y/(1+y)$. The contour $y=\xi/x$, $\xi\in\Gamma_1$, avoids $-1$. The double pole gives $(1-x)\e^{-x}$ from $y/(1+y)^2$. The error integrates against $|\e^\xi|(1+|\xi|^2)$ and the part above a fixed small $|z|$ is exponentially small by Sec.~S1. This proves Eq.~\eqref{eq:traceasym}, including its cubic term.

As a numerical check we integrated $P\int_\Sigma e_z W$ directly before expanding. At $y=1/8,1/2,1,3,8$ we divided by $p^2$ and took secants at seven successively halved wave numbers starting at $1/[8(1+\sqrt y)]$. Extrapolating a quadratic through the last three secants gave $H_3+2\sigma\Theta/5$ within $3\times10^{-5}$. This checks the load separately from the unknown trace.

\lead{A surface formula for the moment.}
For numerical evaluation we can avoid a growing weight on the unknown trace. On each pair $i$ use the two angular components of $2\bn_i^T\nabla^2T(\mathbf y_i)\bn_i$ in place of $b_\ell$ in the lifting, at zero rate. Write
\[
 w_i^T=\sum_{\ell=0,2}\frac{(2/r_i)^{\ell+1}}{\ell+1}b_{\ell,T},
 \qquad
 W^T=\sum_i\left(w_i^T-\tfrac1{10}F_{[2]}(r_i)\mathcal Y(\bn_i)\right).
\]
Indeed $\Delta T=-U_0$, $\Delta b_{0,T}=0$ and $\Delta b_{2,T}=-4\mathcal Y(\bn_i)/15$ in the spectator variable. Thus $Lw_i^T=-(2/5)(2/r_i)^3\mathcal Y(\bn_i)/3=F_{[0]}(r_i)\mathcal Y(\bn_i)/5$. Since $L(F_{[2]}\mathcal Y)=2F_{[0]}\mathcal Y$, $LW^T=0$. On face $i$ let $N_i$ be the inward derivative. Using $F_{[2]}'(2)=0$ and $e[T]-b_{0,T}-b_{2,T}=-4\mathcal Y(\bn_i)/105$ gives
\[
 M=\int_\Sigma e_0 W^T
  +\sum_i\int_{\Sigma_i}\chi_0\left[-\frac4{105}\mathcal Y(\bn_i)
                + N_i\sum_{j\ne i} w_j^T-\frac1{10}e_{[2]}\right].
\]
To justify the transfer apply the weak equation to $W^T\eta(\sqrt{3/2}\rho/R)$. On each face $\sqrt{3/2}\rho=\sqrt{s^2+3}$. This changes the defining cutoff by $O(R^{-2})$ on its transition region, harmless by trace integrability. The cutoff terms in the volume are bounded by $C\sum_i r_i^{-1}$ on $\rho\asymp R$ and integrate against $\chi_0$ to $O(R^{-\epsilon})$, since Sec.~S2 gives $\rho^{2+\epsilon}\chi_0\in L^2$ for $0<\epsilon<\sqrt{10}-3$ and $\|1/r_i\|_{2,\rho\asymp R}=O(R^2)$. The normal derivative of the cutoff on a face is $O(R^{-2})$. Cross terms have $w_j^T=O(s)$ and $N_i w_j^T=O(1)$ for $j\ne i$. In the first integral integrate over angles first. For $s>3$ the same-pair term integrates to zero since translating the exterior harmonic $f_0$ in the gradient difference gives spectator angular degrees four and higher, while $w_i^T$ has degrees at most two.
Finally
\[
 d_*=\frac{97}{60}+\frac85\log 2+P\left[L_{[2]}(\chi_0)-\int_\om\chi_0^2\right].
\]
Here the work derivative follows from Sec.~S1. Before the factor $27/5$, the coefficients of $k^2$ in the inner and outer work are $1/10+(16/27)\log 2$ and $202/405$. The energy derivative follows from Sec.~S2.

\lead{Value of the constant.} Since $1/h_p=1+2p^2/7+O(p^4)$, 
\[
 C_B=\frac{9329}{15120}+\frac5{12}
 \left(-2d_*-\frac{2\Theta}{21}-\frac{5P}2M+\frac{256}{175}-\frac{608}{45}\right).
\]
We evaluated $PM$ and $d_*$ on the dyadic trial fields of Sec.~S4 before the final scalar correction, contracting angular tensors and differentiating the cross terms by a complex step. Degrees 12 and 20 give $(PM,d_*,C_B)=(-1.207006,1.647591,-4.59129)$ and $(-1.206814,1.647561,-4.59147)$. Raising the Gauss order from 32 to 64 changes $PM,d_*$ by less than $10^{-9}$. We have no error bound for $C_B$.

\lead{A check from the density autocorrelation.} Let $R_p(x)=(B/X)(p,x/(2p^2))$. The explicit and contact terms give $848/189+(5/12)(608/45)=1912/189$ for the coefficient of $p^2x$ in $\e^x B$. Dividing by $\e^x X$ and differencing at fixed $0<x_1<x_2$ removes the unknown constant terms,
\begin{equation}
 \frac{R_p(x_2)-R_p(x_1)}{x_2-x_1}
 =-8+\frac{296}{45}p^2+O_{x_1,x_2}(p^3).
 \label{eq:mixsecant}
\end{equation}

We can compute the same two coefficients using only a pair. Write
$f(p,t)=\langle\rho_{\mathbf p}(t)\rho_{-\mathbf p}(0)\rangle/[N S(p)]$,
$h=2\cos(\mathbf p\cdot\br/2)$ and $N_r=2\partial_r$. Removing the pair midpoint phase, the density resolvent is $(h+w)/(z+p^2)$, with
\[
 (z+p^2/2-2\Delta)w=0\quad(r>2),\qquad N_rw=-N_rh\quad(r=2).
\]
Free propagation gives the initial structure factor divided by $z+p^2$. The excess has unordered pair weight $n/2$ after normalization to first order. Green's identity gives
\[
 \widetilde f=\frac1{z+p^2}
 +\frac{n\int_{r>2}hw\dd^3r}{2(z+p^2)}+O(n^2)
 =\frac1{z+p^2}+\frac{n\int_{r=2}(h+w)N_rh\dd S}{2(z+p^2)^2}+O(n^2).
\]
Here $\frac12\int h N_rh\dd S=p^2\widehat m(p)$. Put $\mu=\hat{\mathbf p}\cdot\bn$ and $\kappa^2=(z+p^2/2)/2$, $\Re\kappa>0$. Write $k_\ell$ for the decaying modified spherical Bessel function, with a prime denoting differentiation of its argument. The multiplier from $N_rh$ to $w(2)$ in degree $\ell$ is $-k_\ell(2\kappa)/[2\kappa k_\ell'(2\kappa)]$, tending to $1/(\ell+1)$ with error $O(|\kappa|)$ for $\ell=0,2$. It is bounded uniformly in degree on the inversion sector by rotated coercivity and the exterior trace bound $2\int|\nabla w|^2\ge\int_{r=2}|w|^2$. Since $N_rh=-2p^2\mu^2+O(p^4)$, the degrees zero and two give
\[
 \frac1{2v}\int w N_rh\dd S
 =24p^4\left(\tfrac19+\tfrac4{135}\right)+O(p^4|\kappa|+p^6).
\]
At $z=\xi/t$, $|\kappa|\le C_x p(1+|\xi|^{1/2})$. Inverting and taking the coefficient of $\phi=vn$ in the square gives
\begin{equation}
 \frac{\e^x}{x}[\phi]\, f(p,t)^2
 =-8+\left(\frac{16}5+\frac{152}{45}\right)p^2+O_x(p^3).
 \label{eq:pairdensity}
\end{equation}
The structure factor supplies $16/5$. The pair dynamics supplies $152/45$, the longitudinal particle viscosity contribution to collective diffusion [Vogel and Fuchs, Eq.~(23)]. With $[\phi^2]\zeta_\star=12\eta_s$ for the integrated pair term of the bulk viscosity [Swaroop, p.~29, term $\kappa^P$] and $[\phi^2]\eta_\star=12\eta_s/5$, the two angular channels reproduce the bulk and shear terms, respectively,
\[
 [\phi]\frac{D_0(\zeta_\star+4\eta_\star/3)}
 {n k_{\rm B}T_{\rm bath}a^2}
 =\frac83+\frac{32}{45}=\frac{152}{45}.
\]

The cubic term survives only in degree zero, since the degree-two multiplier has error $O(|\kappa|^2)$ by the explicit radial function $F$. The degree-zero multiplier $1/(1+2\kappa)$ gives $-(16/3)p^4\kappa$ beyond the displayed $p^4$ terms, with remainder $O(p^4|\kappa|^2+p^6)$. The transform in $x$ of $[\phi] f^2$ is $4p^2[\phi]\widetilde f(p,2p^2y+p^2)$, since the free correlation is $\e^{-p^2t}$. At this shifted rate $\kappa=p\sigma$. Thus
\[
 F_1=\e^x[\phi] f^2
 =-8x+\tfrac{296}{45}xp^2-\tfrac{16}3p^3\e^x\mathcal I_y
       \left[\frac{\sigma}{(y+1)^2}\right]+O_x(p^4).
\]

\section{S8. Mixed correlations from collisions}\label{sec:s8}
\lead{Reversing the contact integral.}
Set $\omega=2p^2$, $f_{p,\tau}={\cal I}[F/(z+\omega)](\tau)$.
In Eq.~\eqref{eq:finitewave} the Neumann kernel propagates the source $e_F$ to a second contact weighted by $g_p$. Both contacts use the same measure $\dd\Sigma$, paired to the inward derivative $N_{ij}$ by integration by parts. For the Neumann heat kernel $K_s$ relative to volume measure, Green's identity fixes the normalization
\[
 \mathbb E_\xi\!\int_0^t h(\xi_s)\dd L_{ij}(s)
 =\int_0^t\!\int_{\Sigma_{ij}}K_s(\xi,\eta)h(\eta)\dd\Sigma(\eta)\dd s.
\]
Symmetry interchanges the two contacts at each propagation time $s$. Inverting the filtered source and using boundary occupation for a reflecting triple $\xi_s$ with the local time of Sec.~S5 gives
\[
  V_\chi(t)/P
 =-2\int_\Sigma\mathbb E_{\xi_0}\sum_{i<j}\int_0^t
 e_{f_{p,t-s}}(\xi_0)\,g_{p,ij}(\xi_s)\dd L_{ij}(s)\dd\Sigma(\xi_0).
\]
For fixed $p>0$ the load $g_p$ is bounded. For $\tau\le t$, $e_{f_{p,\tau}}$ has Gaussian decay in the initial spectator gap. Indeed, writing $F_u={\cal I}[F/z](u)$ gives $f_{p,\tau}=F_\tau-\omega\int_0^\tau\e^{-\omega(\tau-u)}F_u\dd u$. The pair formula has a factor $\e^{-k(r-2)}$ whose step response is $\operatorname{erfc}((r-2)/\sqrt{8u})$. The remaining rational factors in $k$ and those of the radial derivative are bounded at infinity and have poles in $\Re k<0$, so their partial fractions give exponentially weighted shifts to larger gaps. With the local-time bound of Sec.~S5 this ensures a finite second moment.

\lead{Sampling and control.}
On face 12 sample the third center in the half nearer sphere 1. Draw distance $r=2+y$ with gap density $\rho(y)=8/r^3$ and cosine relative to $\bn$ uniform on $[-1,1/r]$. The two halves give volume weight $4\pi r(r+1)/\rho(y)$. With $[a,b]_{\rm rot}=15\ang ab\ena_{\rm rot}$, compute gradients by differentiating $[\mathcal Y(\bn),\mathcal Y(\bmw)]_{\rm rot}=P_2(\bn\cdot\bmw)$. Multiplying by $-2P$ and the areas of three contact faces gives
\[
 V_\chi=-10.8\,\mathbb E\left[\frac{r(r+1)}{\rho(y)}
 \sum_{i<j}\int_0^t[e_{f_{p,t-s}}(\xi_0),g_{p,ij}(\xi_s)]_{\rm rot}\dd L_{ij}(s)\right].
\]
In each time block $[b,b+1/4]$ add to the collision sum a multiple of
$\tfrac12[e_{f_{p,t-b}}(\xi_0),\sum_{\rm steps}\Delta_{\rm free}\Psi]_{\rm rot}$,
where $\Psi=-\tfrac{16}3\sum_{i<j}r_{ij}^{-3}\mathcal Y(\hat{\br}_{ij})$.
Compute each free change from the current positions and set a pair's change to zero if the relative displacement reaches $r_{ij}/2$. Isotropy and harmonicity give zero conditional mean.

For $B_{\rm exp}$ we used 64-point Gauss rules in space and in $\sqrt s$. Invert $f_{p,\tau}$ by partial fractions in $k$ including $\pm ip$ and interpolate the field and derivative bilinearly in $\sqrt\tau$ and $\eta^{1/2}$, $\eta=(r-2)/\sqrt{8\tau}<6$, with zero beyond. Doubling to 1280 intervals per coordinate (2048 for the two longest waves) changed $B$ by less than $1.5\times10^{-5}$.

Each estimate in Table~\ref{tab:newwaves} adds a base mean at step $1/256$ and an independent paired change to $1/1024$, using the sum of four Gaussian increments on the coarse grid. We added the two covariance matrices of the means, retaining shared times. Each level had 64 independent batches. Starts per batch were $(2048,3072,2048,2048,1280)$ on the base and $(512,768,512,768,512)$ for the change. Separate pilots set the two control multipliers to $(0.85,0.55)$ for the first three waves and $(0.98,0.88)$ for the last two, which used the stratification and free flights in Sec.~S9.

\begin{table}[!ht]
\centering\small
\caption{First density correction to the mixed correlation. The step change at $9/32$ is finer minus coarser. We interpolated $\e^x B$ linearly between the two delays to locate the zero. Errors are one sampling standard error with no allowance for step or interpolation bias.}
\label{tab:newwaves}
\begin{tabular}{rrrrr}
\toprule
$p$ & $B$ at $9/32$ & $B$ at $5/16$ & Step change & Zero in $x$\\
\midrule
$1/4$ & $0.1843\pm0.0114$ & $-0.1328\pm0.0108$ & $-0.0077\pm0.0038$ & $0.29918\pm0.00109$\\
$1/8$ & $0.0972\pm0.0109$ & $-0.2093\pm0.0106$ & $0.0003\pm0.0048$ & $0.29095\pm0.00109$\\
$1/16$ & $0.1178\pm0.0146$ & $-0.1885\pm0.0141$ & $0.0007\pm0.0075$ & $0.29304\pm0.00146$\\
$1/32$ & $0.0954\pm0.0065$ & $-0.2113\pm0.0062$ & $-0.0079\pm0.0039$ & $0.29077\pm0.00065$\\
$1/64$ & $0.1088\pm0.0082$ & $-0.1982\pm0.0079$ & $-0.0032\pm0.0055$ & $0.29210\pm0.00081$\\
\bottomrule
\end{tabular}
\end{table}

At $x=9/32$ the last two estimates without the control were $0.0991\pm0.0301$ and $0.1354\pm0.0450$. Interpolating $B$ itself raises the zeros by about 0.0002. Finite-wave shifts can cancel. At $p=1/8$, $x=9/32$, the contact part lies 0.030 below its limiting value while the explicit part lies 0.024 above its limit. These sign measurements alone cannot determine the long-wave coupling.

\section{S9. Independent test of the integrated contact stress}\label{sec:s9}
Holding the initial pair load at a real rate $0\le a_*\le1$, reversibility as in Sec.~S8 gives the following truncation of $D(a_*)=-P\mathcal T(\chi_{a_*})$ at time $H$,
\begin{equation}
 D_H(a_*)=-2P\int_\Sigma e_{a_*}(\xi_0)
 \mathbb E_{\xi_0}\sum_{i<j}\int_0^H
 \e^{-a_*s}\mathcal Y(\bn_{ij,s})\dd L_{ij}(s)\dd\Sigma(\xi_0).
 \label{eq:baretrace}
\end{equation}
This calculation uses neither a three-body projection nor a viscosity input.

\lead{Control of the horizon.} We show that $D(a_*)-D_H(a_*)=O(\e^{-a_*H}H^{-3/4})$ for $H\ge1$. Throughout this argument keep the source fixed. Let $u_\sigma$ solve $\cD_\sigma(u_\sigma,f)=L_{a_*}(f)$, so that $u_{a_*}=\chi_{a_*}$. The face source is in angular degree two and bounded by $Cd^{-5}$ uniformly in $a_*$ (Sec.~S2). For $|\arg\sigma|\le\pi/2+0.015$ take $w=\min(\rho^b,N)$ and $v=wu_\sigma$ with $0\le b\le3$. In the test by $w^2\bar u_\sigma$ the real gradient term is $\cD_0(v,\bar v)-\int|\nabla\log w|_D^2|v|^2$. The absolute imaginary part is at most $2b\cD_0(v,\bar v)/\sqrt{10}$ by Sec.~S2. Rotate by $-0.03\,\mathrm{sgn}(\arg\sigma)$. The lower bounds on the real gradient and mass factors are respectively
\[
 \cos(0.03)(1-b^2/10)-2b\sin(0.03)/\sqrt{10}>0,
 \qquad \sin(0.015)|\sigma|.
\]
With $b=3$ the homogeneous trace bound and the weighted source norm give $\|\rho^3u_\sigma\|_{2,\Sigma}+\|\rho^2u_\sigma\|_2\le C$, including zero rate. For $u_\sigma-u_0$ use $b=1$. Its volume source paired with the weighted test is bounded by $|\sigma|\|\rho^2u_0\|_2\|w(u_\sigma-u_0)/\rho\|_2$. Thus $\|\rho(u_\sigma-u_0)\|_{2,\Sigma}\le C|\sigma|$. Splitting the face at $R=|\sigma|^{-1/2}$ yields, for small rates,
\[
 \|u_\sigma-u_0\|_{1,\Sigma}\le C(|\sigma|R^{1/2}+R^{-3/2})=O(|\sigma|^{3/4}).
\]
For $|\sigma|\ge1$ use the high-rate trace bound of Sec.~S1 on both sides of the weighted estimate to obtain $\|\rho^3u_\sigma\|_{2,\Sigma}\le C|\sigma|^{-1/2}$.

The trace integral is holomorphic by locally uniform convergence of its spatial cutoffs. Invert $-P\mathcal T(u_\sigma)$ on the contour of Sec.~S1 in the narrower sector. The resulting kernel is $O(s^{-1/2})$ at small $s$. For $s\ge1$ subtract the constant $-P\mathcal T(u_0)$ and invert on radius $1/s$, obtaining $O(s^{-7/4})$. With a bounded spatial cutoff on the terminal face, symmetry of the Neumann heat kernel and the boundary occupation formula of Sec.~S8 identify its discounted integral up to $H$ with Eq.~\eqref{eq:baretrace} with that cutoff. The uniform local-time bound of Sec.~S5, $e_{a_*}\in L^1(\Sigma)$ and bounded terminal harmonic allow removal of the cutoff at finite $H$. The contour estimates hold uniformly for these cutoffs. Integrating the signed kernel from $H$ to infinity proves the assertion. At zero rate use continuity from positive $\sigma$ with the source still fixed. The estimate concerns the signed expectation. It provides neither a numerical constant at $H=128$ nor a bound on time-step bias.

\lead{Sampling.} Use Sec.~S8 with initial weight $e_{a_*}$ and terminal weight $\e^{-a_*s}\mathcal Y$. In each quarter-time block evaluate the discount for the harmonic control at the start of the block. Use one randomized point per cell of an $(M/8)\times8$ grid in gap and conditional cosine probabilities for $M$ starts per batch.

For this test and the two longest waves of Sec.~S8, group steps within each block into the longest coarse-grid interval $\delta$ with every gap on both grids at least $18\sqrt\delta$. Use one shared Gaussian displacement over $\delta$, resolving impacts. Otherwise take ordinary steps. The reflection principle for normal displacement of variance $4\delta$ bounds the probability of a missed encounter per pair and grid by $2\Pr(N(0,1)\ge9)$. This gives no bound on weighted bias. Choosing the step before sampling preserves the zero mean of the harmonic control.

\lead{Integrated stress at zero rate.} For $H=128$ we used 64 independent batches at each level, with $M=2560$ for step $1/256$ and $1024$ for the paired change to $1/1024$. A separate pilot fixed the control multipliers at 0.98 and 0.88. We estimate $D_{128}(0)=1.829\pm0.017$ ($1.911\pm0.090$ without the control). The corresponding degree-20 energy and direct projected trace are 1.82670 and 1.95796. The changes from $1/64$ to $1/256$ and then to $1/1024$ were $-0.0191\pm0.0176$ and $-0.0021\pm0.0102$. Extending $H$ from 64 to 128 gave $-0.0015\pm0.0031$. The errors reflect sampling alone. The horizon bound gives no numerical error bar at $H=128$.

\section{S10. Stress increments and the viscosity derivative}\label{sec:s10}
\lead{Two density coefficients.}
Set $p=Qa$ and $x=2p^2t>0$. With $f$ the normalized density autocorrelation, define $F_1=\e^x[\phi]f^2$. Since $[\phi^0] f^2=\e^{-x}$, the ratio $\mathcal A_p=C/[C(0)f^2]$ in the Letter has coefficients $\e^xX$ and $\e^x B-\e^x X F_1$. By Sec.~S7 the terms proportional to $x$ cancel at orders $p^0$ and $p^2$, since
$-40/3+8(5/3)=0$ and $1912/189-(5/3)(296/45)+8(20/189)=0$. Thus
\begin{equation}
\begin{aligned}
 {}[\phi^0]\mathcal A_p&=\tfrac53+\tfrac{20}{189}p^2+O_x(p^4),\\
 {}[\phi]\mathcal A_p&=\tfrac{25}{8}+\tfrac5{12}\Theta+C_Bp^2+O_x(p^3).
\end{aligned}
\label{eq:constantheight}
\end{equation}
The static shear response in thermal units is $Q_x\partial_{Q_y}[nS(Q)]$. Its leading term is $2n^2S_0^2 C_2 Q_xQ_y$ by the Ornstein--Zernike relation. Thus the long-wave ratio is the full vertex divided by the static one at these orders. The expansion excludes $x=0$, where the ratio is one.

In the isotropic bulk the traceless tensor is proportional to $Q_iQ_j-\delta_{ij}Q^2/3$. From shear at an oblique wave of the same magnitude one therefore obtains
\[
 \mathcal C_\parallel(t)=\frac{2VQ^2}{3Q_xQ_y} C(\mathbf Q,u),\qquad
 \mathcal C_\parallel(0)=\frac{4N}{3}p^2\frac{\dd S}{\dd(p^2)}.
\]
Writing $c^*=\widehat c(Q)/a^3$, we have $1/S=1-3\phi c^*/(4\pi)$, hence
\[
 Z_p=\frac{27\phi}{16\pi}\frac{S(p)^2}{S_0}
 \frac{\dd c^*}{\dd(p^2)}(\mathcal A_p-1).
\]
The overlap moments $5\int_0^1 y^4(8-6y+y^3/2)\dd y=53/16$ and $7\int_0^1 y^6(8-6y+y^3/2)\dd y=31/10$ give the first density correction to the second and fourth radial moments of $c$ (Sec.~S3). Expanding the Fourier kernel $\sin(Qr)/(Qr)$ gives
\[
 \frac{\dd c^*/\dd(p^2)}{64\pi/15}
 = 1-\tfrac27p^2+\phi(\tfrac{53}{16}-\tfrac{31}{35}p^2)+O(p^4)+O(\phi^2).
\]
Multiplication by $S^2/S_0=1+\phi(-8+32p^2/5+O(p^4))+O(\phi^2)$ and substitution of Eq.~\eqref{eq:constantheight} yield
\begin{equation}
\begin{aligned}
 {}[\phi]Z_p&=\tfrac{24}5(1-\tfrac{8}{63}p^2)+O_x(p^4),\\
 {}[\phi^2]Z_p&=3\Theta+(\tfrac{686}{25}-\tfrac67\Theta+\tfrac{36}{5}C_B)p^2+p^3D_3(x)+O_x(p^{3+\beta}).
\end{aligned}
\label{eq:incrementorder}
\end{equation}
The constants are the two coefficients of $E_\star'(\phi)$ with $E_\star=\eta_\star/\eta_s$. Both $p^2$ corrections are independent of $x$. This proves Eq.~(13) of the Letter. Using the full $E=\eta_B/\eta_s$ at fixed concentration is a separate hypothesis.

\lead{Why the delay first enters at cubic order.} Here $0<\beta<1/2$ as in Sec.~S7. Both correlations contribute. In $\e^x B$ the cubic coefficient is $-(25/24)\e^x\mathcal I_y[H_3(y)/(y+1)]$. Including the density autocorrelation combines the two same-face and density factors $64\sigma y/(y+1)^2$ and $64\sigma/(y+1)^2$ into $64\sigma/(y+1)$. This gives
\[
 D_3(x)=\e^x\mathcal I_y\left[
 \frac{(121/4+3\Theta)\sigma-128yJ_3(y)}{y+1}\right].
\]
Talbot and de Hoog inversion give $34.23,27.95,24.22$ at $x=1/4,3/8,1/2$, respectively. The expansion supplies no error bound at the measured wavelengths. We use the full pair solution there.

\lead{The measured quantity.}
In units $a=D_0=k_{\rm B}T_{\rm bath}=1$, sample the fundamental axial waves $p=2\pi/L$ in a periodic cube of side $L$. We measure the longitudinal component directly since the cube has only cubic symmetry. Use the flights of Sec.~S5 with independent Gaussian displacements of variance $2h$ per coordinate. After random sequential placement discard 12 diffusion times. Let $g$ be the incoming relative normal approach in displacement units and $\lambda$ the fraction of the step elapsed at impact. For axis $k$ correlate each collision impulse $g(1/3-n_k^2)$ with the intensity $I_k=|\rho_{p\mathbf e_k}|^2$. The attempted normal displacement has second half-moment $2h$. Use the intensity at impact for zero lag and linear interpolation between grid times for positive lags. Divide by observation time and average over directions of time and axes. For $f$ use grid positions and the measured equal-time normalization.

For variance reduction we use gradients of the intensity and of a pair shear field contracted with the fresh Gaussian displacement. These have zero conditional mean at the start of the step. The reverse controls use the negative final velocity by phase-volume preservation. The intensity control decays by $\exp(-2p^2h\,a_*)$ per step, with $a_*=2.1$ at $\phi=0.10$ and 2.9 otherwise. The estimator and all control weights are given in \texttt{stress/simulate.py}.

\lead{Step dependence.}
Consider an ideal equilibrium step in a fixed configuration domain $\Omega_L$. For two
smooth position tests $u,v$ satisfying the reflecting condition on
every face, let $P_h$ be the flight step and $T_h$ the Neumann heat
step. Use normalized volume for the inner product. Then
\[
 \langle u,(P_h-T_h)v\rangle=
 -\frac{h^2}{3|\Omega_L|}\int_{\partial\Omega_L}
  \mathrm{II}_{\rm out}(\nabla_\tau\bar u,\nabla_\tau v)\,\dd\Sigma
 +o(h^2).
\]
Indeed let $K$ be the self-adjoint generator of the unit-speed billiard
group $e^{isK}$ in phase space, $J$ the position lift and $\theta$ the
uniform direction. Equilibrium reversal gives
$P_h=J^*\mathbb E_r\cos(r\sqrt h K)J$ with $r$ the speed of a
Gaussian of covariance $2I$. Along each flight the first derivative
of $u$ has no jump at reflection, so $K^2Ju=-\theta^T D^2u\,\theta$.
Expanding the cosine in the pairing is valid through $h^2$ by the
spectral theorem applied to $K^2Ju,K^2Jv$. The first moments agree.
The difference of the second coefficients is
$(\langle D^2u,D^2v\rangle-\langle\Delta u,\Delta v\rangle)/3$
by the Gaussian fourth moment. Integration by parts on the faces gives
the displayed result, with the second fundamental form taken with the
outward normal. This one-step identity motivates the linear fit over a
fixed delay. This argument for smooth tests gives no error bound for the collision observable or the steps used here.

\lead{Test at a collision.} In equilibrium the flux through a contact supplies one normal speed factor. The impulse supplies a second. For an isolated pair integrate the outgoing Gaussian with this squared weight. Conditional on a remaining fraction $b$ of the collision step, a delay $mh$ samples the two grid values after that step with operator
$bP_h^{m-1}+(1-b)P_h^m$. Integrate $b$ uniformly from zero to one. We propagated the degree-two angular component by radial quadrature, including the reflected rays. At the five waves of Fig.~2(c) the resulting bias in the delay mean of $\phi[\phi]Z_p$ at $\phi=0.15$ ranges from 0.0506 to 0.0561 at $h=1/64$, from 0.0135 to 0.0149 at $1/256$, from 0.00348 to 0.00386 at $1/1024$ and from 0.000885 to 0.000979 at $1/4096$. The change on quadrature refinement is below $10^{-8}$ in $X$. The ratios of successive biases approach four for one pair. The many-particle test below uses no assumed pair value for the slope.

\lead{Independent viscosity measurements.}
In a step $j$ put $D=\bn\bn^T-I/3$, $A_j=\sum 2(1-\lambda)gD$ and $B_j=\sum 2\lambda gD$, summing over impacts. For intervals of length $T$ form
\[
 Q_T=\sum_j B_j:A_j+2\sum_{j<k}B_j:A_k .
\]
Estimate $E$ by $3\pi/(10V)$ times the secant slope of $\langle Q_T\rangle$ between $T=1$ and 2. For the dimensionless response $g=\tau\mathcal G/\eta_s$ this window measures $\int_0^1g(t)\dd t+\int_1^2(2-t)g(t)\dd t$ in continuous time. One shear component has long-time variance slope twice its integrated stress correlation. Contraction multiplies this by ten under isotropic averaging, and $\eta_s=1/(6\pi)$. For a flat reflecting wall, initial gap $r$ and attempted approach $G\sim{\cal N}(0,4h)$, $2(G-r)_+$ has the same expectation as the Brownian regulator $(|G|-r)_+$. Time reversal gives the other endpoint. The same-step product $4r(G-r)_+$ integrated over gaps has mean $\mathbb E|G|^3/3$, the integrated second moment of the regulator. Curvature and multiple impacts can still bias the estimate.

For Table~\ref{tab:visc}, take the centered concentration difference with half-width 0.025 and use the center itself for $2E/\phi$. Within each derivative we used independent streams for the flanks, center, equilibrium structure and stress increment. Adjacent derivatives can share a flank. At each concentration the primary viscosity estimate used 96 streams of duration 256 at $h=1/512$, with origins every $1/8$ after 200 Metropolis sweeps and eight diffusion times. The finer step used 96 streams of length 160. The 64-sphere size check at $\phi=0.15$ used 72 of length 96 at $h=1/512$.

\begin{table}[htbp]
\centering
\caption{Finite-window viscosity estimates for the cubic cells. The final two columns give the derivative at $h=1/2048$ or using the secant between $T=2$ and 4, changing one setting at a time. Errors are one sampling standard error.}
\label{tab:visc}
\small
\begin{tabular}{rrcccc}
\toprule
$\phi$ & $N$ & $E'$ & $2E/\phi$ & Finer step & Later window\\
\midrule
0.10 & 32 & $0.5944\pm0.0063$ & $0.5362\pm0.0036$ & $0.5994\pm0.0079$ & $0.5957\pm0.0092$\\
0.15 & 32 & $1.0741\pm0.0145$ & $0.8938\pm0.0064$ & $1.0561\pm0.0169$ & $1.0744\pm0.0201$\\
0.20 & 32 & $1.8721\pm0.0276$ & $1.3916\pm0.0081$ & $1.8996\pm0.0375$ & $1.8420\pm0.0394$\\
0.25 & 64 & $3.2782\pm0.0536$ & $2.0757\pm0.0138$ & $3.2686\pm0.0659$ & $3.1604\pm0.0770$\\
\bottomrule
\end{tabular}
\end{table}

At $\phi=0.15$ the 64-sphere check gives $1.1005\pm0.0261$. A cubic through four concentrations shifts $E'$ by $-0.0119\pm0.0122$. At the finer step replacing $Q_T$ by $\|\sum_j(A_j+B_j)/2\|_F^2$ changes $E'$ by $-0.0214\pm0.0031$. These checks share data.

\lead{What the time window measures.} For reversible diffusion the stress autocorrelation $g(t)$ has nonnegative spectral weights. Thus $E_t$ is nondecreasing and concave. For the same continuum system the secant estimates $\int_1^2 E_t\dd t$, between $(E_1+E_2)/2$ and $E_2$. Its sampling error excludes the uncertainty in replacing this average by $E_\infty$.

\lead{Equilibrium normalization.}
At $\phi=0.10,0.15$ we used the grand canonical number variance divided by the mean, $S_0=0.4575\pm0.0007,0.3111\pm0.0005$, respectively. In a cube of side 14 run 64 independent Metropolis chains with uniform insertions and random deletions, including proposal odds. After 100 sweeps sample every fourth of 60\,000 sweeps. Reweight by $\exp(\delta\mu N)$ to the target mean in each jackknife sample. At $\phi=0.20,0.25$ we used the \href{https://doi.org/10.1063/1.1672048}{Carnahan--Starling} compressibility
$S_0=(1-\phi)^4/(1+4\phi+4\phi^2-4\phi^3+\phi^4)$,
giving 0.2123 and 0.1444. We assigned a relative uncertainty of 0.13\% from comparison at the lower concentrations. Using the ten-term virial values instead raises the cubic-cell increments at 0.20 and 0.25 by 0.26\% and 0.32\%, respectively. The assignment does not cover this entire difference.

\lead{Window and extrapolation.}
At each $p$ round $t=x/(2p^2)$ for $x=1/4,3/8,1/2$ to the nearest multiple of $1/64$ and use those same times at all steps. At the resulting $x_i$ let
\[
 W_i=Z_p(x_i)-\delta_{\rm pair}(p,x_i),\quad
 \delta_{\rm pair}(p,x_i)=\phi\big([\phi]Z_p(x_i)-24/5\big),\quad
 \overline W=\tfrac13\sum_i W_i,\quad \Delta=W_3-W_1.
\]
Use the full $X$ of Sec.~S6 and the zero-density $c^*$ for $[\phi]Z_p$. At each step pool independent streams of the same duration before taking ratios. Delete one stream at a time jointly across delays, axes, origins and normalizations. Weight fits by inverse jackknife variances at fixed $S_0$ and apply the weights of the mean to all three readings. Propagate the common $S_0$ error once through the uncorrected increments.

\lead{Prediction at a fourth step size.} At $\phi=0.15$ the interpretation of the 128- and 192-sphere cells depended on the uncertain three-body wave correction. We therefore measured three additional sizes at this concentration. For each size in Table~\ref{tab:scan}, fit $\overline W$ to $a_N+b_N h$ at $1/h=64,256,1024$ and predict the mean at $1/h=4096$. We fixed this test and the sample sizes before examining the 2176 new streams. Durations excluding burn-in and padding are 384 except on the finest grid at $N=432,864$ (256 and 128, respectively). Divide each residual by the quadrature sum of the two errors at fixed $S_0$. The common pair shift cancels. The sum of squares is $3.09$ for five nominal degrees of freedom. A fit in $\sqrt h$ gives $4.04$, so the test alone cannot identify a power.

\begin{table}[htbp]
\centering
\caption{Independent test of the fourth step and estimate at zero step. The first two estimates of $\overline W$ use disjoint streams. The last uses all four grids. Parentheses give one sampling standard error at fixed $S_0$.}
\label{tab:scan}
\small
\begin{tabular}{rrrrrrr}
\toprule
$N$ & $p^2$ & New streams & Predicted & Measured & Residual (s.d.) & $h\to0$ \\
\midrule
128 & 0.1689 & 256 & $1.092(19)$ & $1.102(22)$ & $+0.36$ & $1.095(15)$ \\
192 & 0.1289 & 256 & $1.082(30)$ & $1.055(31)$ & $-0.62$ & $1.068(22)$ \\
256 & 0.1064 & 384 & $1.054(30)$ & $1.117(33)$ & $+1.42$ & $1.081(23)$ \\
432 & 0.0751 & 768 & $1.079(19)$ & $1.063(49)$ & $-0.30$ & $1.076(18)$ \\
864 & 0.0473 & 512 & $1.125(47)$ & $1.235(157)$ & $+0.67$ & $1.134(46)$ \\
\bottomrule
\end{tabular}
\end{table}

\lead{Extrapolation to long wavelengths.} Regress the five zero-step estimates on $p^2$ to obtain the intercept $A$ in Fig.~2(c). The joint fits in Table~\ref{tab:models} use $A+Bp^2+(C+Dp^2)h+(F+Gp^2)h^\alpha$. Since $p^3=6\pi^2\phi/N$, a cubic correction and a $1/N$ effect are indistinguishable.

\lead{Do the three delays give the same limit?} The primary fit gives $1.041$, $1.055$ and $1.130$. The endpoint contrast $\Delta$ is 2.10 sampling errors above zero. For the joint test form $d=(W_2-W_1,W_3-W_1)^T$ from the extrapolated values and propagate the full covariance $V_d$. For two degrees of freedom, $d^TV_d^{-1}d=5.12$ gives a nominal tail probability of 0.0775. Omitting the coarsest step gives 0.165 and adding $h^{3/2}$ in each cell gives 0.227. The fits share data. These probabilities account for sampling alone.

\begin{table}[htbp]
\centering
\caption{Extrapolations of the same five cells at $\phi=0.15$. Errors include the common $S_0$ uncertainty. They exclude model choice. For sequential fits $\chi^2$ sums both stages at fixed $S_0$.}
\label{tab:models}
\small
\begin{tabular}{lccc}
\toprule
Fit & $A$ & $\Delta$ at $p=0$ & $\chi^2$/d.o.f. \\
\midrule
Linear in $h$, then in $p^2$ & $1.076(29)$ & $0.090(43)$ & 8.1/13 \\
Omit $h=1/64$ & $1.048(40)$ & $0.087(59)$ & 5.8/8 \\
Add $p^3$ & $1.233(124)$ & $0.113(182)$ & 6.4/12 \\
Add $p^4$ & $1.197(99)$ & $0.106(145)$ & 6.5/12 \\
Add $h^{3/2}$ in each cell & $1.042(46)$ & $0.085(68)$ & 5.8/8 \\
Joint, $\alpha=3/2$ & $1.042(46)$ & $0.084(67)$ & 8.6/14 \\
Joint, $\alpha=2$ & $1.045(43)$ & $0.085(63)$ & 8.5/14 \\
Joint, $\alpha=1/2$ & $1.011(87)$ & $0.070(128)$ & 8.8/14 \\
\bottomrule
\end{tabular}
\end{table}

At 0.10 and 0.20 the cubes give no consistent separation. For $N=128$ at 0.20 the linear step fit gives $\chi^2=6.21$ for two degrees of freedom. At 0.25 we have only one size.

\lead{Fixed delay in elongated cells.}
Two density modes decay on the scale $g=2p^2t/S_0\sim1$. We measured waves along the long axis of $w\times w\times L_x$ cells at $h=1/64,1/256$. For $w=8,10$ the cells contained 128 and 160 spheres, respectively. At $\phi=0.25$ we also used 256 spheres at $w=8$ and, on the coarser grid only, 240 at $w=10$. Table~\ref{tab:fixed} uses both widths at 0.10 and 0.15 and $w=10$ at 0.20 and 0.25. At $t=1$ the records span $g=0.025$ to 0.89, 0.082 to 1.30, 0.33 to 1.33 and 0.34 to 3.05, respectively. On the finer grid the minimum at 0.25 is 0.76.

We used one axis and subtracted the product of the mean axial stress and mean intensity. Cubic symmetry would force the mean stress to vanish. For $S_0$ the pressure series through the tenth virial coefficient (\href{https://doi.org/10.1007/s10955-005-8080-0}{Clisby and McCoy}, Table~1, $D=3$) gives 0.4565, 0.3108, 0.2117 and 0.1439. Only the variance-reduction weights use $a_*=1/S(p)$ from the hard-sphere Percus--Yevick solution of \href{https://doi.org/10.1103/PhysRevLett.10.321}{Wertheim} and \href{https://doi.org/10.1063/1.1734272}{Thiele}.

Separate cubes of 64 spheres at ten volume fractions from 0.06 to 0.275 give $E_t$. We fit $E_t=I_2(t)\phi^2+I_3(t)\phi^3$ plus terms of orders four to six, with a step error linear in $h$ and a finite-size correction of order $1/N$. Here $I_2(t)$ is exact and $I_3(t)$ comes from the degree-20 projection. The fit gives $\partial_\phi E_t$ and $2E_t/\phi$ (Table~\ref{tab:fixed}).

\lead{Sensitivity to the viscosity estimate.} At $\phi=0.15$, Table~\ref{tab:fixed} gives $2E_2/\phi=0.9058\pm0.0012$. The intercept in Fig.~2(c) lies 5.8 combined sampling errors above this estimate and 6.1 above the 32-sphere estimate in Table~\ref{tab:visc}. The estimates differ in time window, size and step treatment. Neither comparison bounds the separation from the infinite-time pair count.

\lead{Corrections to the intercepts.} The tabulated intercepts include four corrections.
(i) At each step we divide by $\partial_\phi(E_{t,h}r_h)/\partial_\phi E_{t,0}$. The second subscript denotes the step, and $r_h$ is a quadratic fit in $\phi$ to the ratio of two estimators of the accumulated stress measured in cubes, one of them the estimator that enters the increment. This factor uses the same fit of $E_t$ as the derivative.
(ii) We subtract the finite-wave shift through order $\phi^2$.
(iii) We subtract a shift of order $1/N$ that uses the fitted derivative. At $t=1$ it changes the four intercepts by $+0.0005$, $+0.0008$, $+0.0014$ and $-0.0024$.
(iv) We subtract a modeled effect of the cell width, which reaches 1.5\% at $w=8$, $\phi=0.10$ and $t=2$. We introduced it after inspecting the data.

\lead{Records in the fits.} At each step we fit a constant and a $p^2$ term to all records with $p^2\le0.21$. If fewer than three records qualify, we take the three of smallest $p^2$. A record is one wave in one cell and one series of delays. We then combine the two steps with inverse variance weights. The errors come from a jackknife over 40 groups of time blocks in each run.
At $\phi=0.20$ each step has four records at only two distinct values, $p^2=0.0352$ and 0.1406, so these fits do not test the linear form.
At $\phi=0.25$ on the finer grid two records have $p^2=0.0549$ and two tie for third at 0.2197. At $t=1$ retaining the first tied record gives $3.146\pm0.073$, the other $3.225\pm0.080$ and both $3.183\pm0.068$. At $t=1/2,2$ the choice shifts the intercept by at most 0.7 standard errors.

We selected the wider cells at 0.20 and 0.25 after observing excess accumulated stress at $w=8$. The narrow cells give $1.834\pm0.022$ and $3.23\pm0.05$ at $t=1$. The samples include additional coarse runs chosen after initial measurements.

\lead{Shared calibration.} The trajectories are independent but corrections (i), (iii) and (iv) use the same fitted $E_t$ as the benchmarks. Redrawing stresses, step ratios and increments 2000 times, refitting $E_t$ and repeating (i) and the step combination gives correlation 0.38 between intercept and derivative at 0.10 and below 0.2 elsewhere. We held weights, width and additive shifts fixed. With these joint errors every intercept lies within 1.8 standard errors of the derivative. The smallest separation from pair counting is 14.0 at $t=1$ and 6.7 at $t=2$.

Omitting (i)--(iv), extrapolating each wave linearly in $h$ where possible and fitting all widths at $p^2\le0.21$ gives $0.586\pm0.005$, $1.064\pm0.013$, $1.815\pm0.031$ and $3.21\pm0.09$ at $t=1$, including covariance within runs. Against a second fit of the stress data the minimum separation from pair counting is 9.8 standard errors. Restricting to $g\le0.5$ reduces it to 4.08. At the two highest concentrations only two distinct waves then remain.

\begin{table}[htbp]
\centering
\caption{Extrapolated intercept of the stress increment at fixed delay in elongated cells, at zero time step. Digits in parentheses give one nominal standard error, which includes sampling and part of the step calibration. The width model is held fixed. The columns share the fit of $E_t$ and are not independent.}
\label{tab:fixed}
\small
\begin{tabular}{rrccc}
\toprule
$\phi$ & $t$ & Intercept & $\partial_\phi E_t$ & $2E_t/\phi$\\
\midrule
0.10 & 0.5 & 0.5767(11) & 0.5749(5) & 0.5176(4)\\
 & 1 & 0.5942(17) & 0.5914(7) & 0.5396(6)\\
 & 2 & 0.595(2) & 0.5926(10) & 0.5439(8)\\
0.15 & 0.5 & 1.057(4) & 1.0516(10) & 0.8762(6)\\
 & 1 & 1.070(5) & 1.0686(15) & 0.9021(9)\\
 & 2 & 1.069(9) & 1.071(2) & 0.9058(12)\\
0.20 & 0.5 & 1.819(14) & 1.821(3) & 1.3583(10)\\
 & 1 & 1.825(19) & 1.842(4) & 1.3870(15)\\
 & 2 & 1.80(4) & 1.847(6) & 1.392(2)\\
0.25 & 0.5 & 3.13(4) & 3.168(8) & 2.058(2)\\
 & 1 & 3.15(7) & 3.206(11) & 2.093(3)\\
 & 2 & 3.25(17) & 3.197(16) & 2.097(5)\\
\bottomrule
\end{tabular}
\end{table}

\section{S11. Increment at fixed delay}\label{sec:s11}
Use the units of Sec.~S3, in which $\tau=1$, and write $E_t=\eta_s^{-1}\int_0^t{\cal G}(s)\dd s$ at fixed $\phi$. Sections~S5 and S10 give the limit $p\to0$ at fixed $t$ for the first two density coefficients. Here we state conditions under which the same limit holds at fixed concentration. We have not proved these conditions.

\lead{Equation for the correlation.} Take the bulk limit at $p>0$ in an isotropic fluid. Let $B$ be the volume integral of the axial traceless contact stress and $\rho_p$ a density wave along that axis. Let $L_p$ be the longitudinal contact stress of Sec.~S3, summed over pairs with the phase of each pair, and $K_p=L_p+(1/S(p)-1)\rho_p$. In the weak sense the backward generator $\mathcal L$ gives $\mathcal L\rho_p=-p^2\rho_p+p^2L_p=-(p^2/S)\rho_p+p^2K_p$. The product rule for $|\rho_p|^2$ adds the constant $2Np^2$, whose correlation with $B$ vanishes by isotropy. With reversibility, for $s>0$,
\begin{equation}
 \partial_s\langle B(s)|\rho_p|^2\rangle=-\frac{2p^2}{S(p)}\langle B(s)|\rho_p|^2\rangle
 +2p^2\,\Re\langle B(s)K_p\bar\rho_p\rangle .
 \label{eq:source11}
\end{equation}
Put $\mathcal C_p(s)=\langle B(s)|\rho_p|^2\rangle/V$ and let $H_p(s)=\Re\langle B(s)K_p\bar\rho_p\rangle_{\rm c}/V$ be the connected correlation per volume. Then
\[
 \mathcal C_p(t)=\e^{-2p^2t/S(p)}\mathcal C_p(0)+2p^2\int_0^t\e^{-2p^2(t-s)/S(p)}H_p(s)\dd s .
\]

\lead{Assumptions.} (a) $0<S_0<\infty$, and $S(p)$ has a bounded derivative with respect to $p^2$ near $p=0$. Then $\mathcal C_p(0)=(4n/3)p^2\,\dd S/\dd(p^2)=O(p^2)$. (b) For $0<s\le t$ the full connected correlation in real space behind $H_p(s)$ has absolute spatial moments of orders zero and two bounded by a function $M_t(s)$ with
\[
 \int_0^t M_t(s)\dd s<\infty ,
\]
uniformly for activities near the one considered. This correlation includes the terms in which the same pair is in contact at both times and those in which the density label sits on a contacting sphere. For contact measures the moments refer to the total variation. (c) At nonzero $p$ the canonical and grand canonical bulk correlations agree, and the thermodynamic limit may be exchanged with the derivative with respect to activity below.

The bound in (b) cannot be uniform down to $s=0$. A pair in contact at time zero returns to contact at short times, and Sec.~S1 gives $G_2(s)=18\sqrt2/(5\sqrt{\pi s})+O(1)$. Terms with coincident pairs therefore diverge as $s^{-1/2}$, which is integrable. A decay assumed only for three separated positions would leave these terms out.

\lead{Limit.} The normalized spectral measure of $\rho_p$ has first moment $p^2/S(p)$, so Jensen's inequality gives $\e^{-p^2t/S(p)}\le f(p,t)\le1$. By (a) the initial term contributes $O_t(p^2)$ to $Z_p$. In the integral, replacing the exponential and $f^2$ by one costs the same order by (b). Equation~(13) of the Letter becomes
\[
 Z_p(t)=\frac{27}{8nS_0}\int_0^t H_p(s)\dd s+O_t(p^2).
\]
By (b) the limit $p\to0$ may be taken inside the integral. There $\rho_p$ becomes the deviation of the number of spheres from its mean. The dynamics conserves this number. In a grand canonical average at activity $\zeta$, correlating with it equals $\partial/\partial\log\zeta=nS_0\partial_n$ at fixed microscopic dynamics. The scalar part of $L_p$ and the density term in $K_p$ drop out by rotational symmetry at every activity. The autocorrelation of the axial traceless stress is $4/3$ times that of the shear stress. Hence $H_0(s)=(4/3)\,nS_0\,\partial_n{\cal G}(s)$. With $\phi=4\pi n/3$ and $\eta_s=1/(6\pi)$,
\begin{equation}
 \lim_{p\to0}Z_p(t)=\frac{27}{8nS_0}\,\frac43\,nS_0\,\partial_n\frac{E_t}{6\pi}=\partial_\phi E_t .
 \label{eq:limit11}
\end{equation}
At order $\phi$ this gives $[\phi]Z_p\to2I_2(t)$ with $I_2(t)=\int_0^t G_2(s)\dd s$. Inverting the transform $\widetilde X$ of Sec.~S6 at $p=0.05$ gives $[\phi]Z_p=4.2390$, 4.5898 and 4.7419 at $t=0.5$, 1 and 2, against $2I_2=4.2429$, 4.5930 and 4.7443.

\lead{What the limit leaves open.} Equation~\eqref{eq:limit11} takes $p\to0$ before $t$ grows, and the constants in $O_t(p^2)$ may grow with $t$. A term $p^2\e^{-cp^2s}$ in $H_p(s)$ with $c>0$ vanishes at every fixed $s$ but integrates to $(1-\e^{-cx/2})/c$ up to $t=x/(2p^2)$. The relation therefore gives no error bound at fixed $x$, which the stress tail requires.